\documentclass[conference,compsoc]{IEEEtran}
\IEEEoverridecommandlockouts

\usepackage{hyperref}

\usepackage{amsmath,amssymb,amsfonts}
\usepackage{algorithmic}
\usepackage{textcomp}
\usepackage{xcolor}
\usepackage{colortbl}
\usepackage{bbding}
\usepackage{pifont}
\usepackage{lipsum}
\usepackage{makecell}
\usepackage{caption}
\usepackage{xspace}
\usepackage{multirow}
\usepackage{tikz}
\usepackage{array}
\usepackage{url}
\usepackage{mdframed}
\usepackage{tcolorbox}
\tcbuselibrary{skins,breakable,listings}
\usepackage{subfigure}
\usepackage{tikz}
\usepackage{url}
\usepackage{tikz}
\usepackage{booktabs}
\usepackage{filecontents}
\usepackage{xcolor}
\usepackage{listings}
\lstdefinelanguage{Trampoline}{
  alsoletter={_*0123456789},
  morekeywords=[1]{csrw,csrr,sd,ld,mv,li,add,slli,bnez,beqz,vmrun,.word},
  morekeywords=[2]{sp,zero,ra,gp,tp,
                   x0,x1,x2,x3,x4,x5,x6,x7,x8,x9,x10,x11,x12,x13,x14,x15,
                   x16,x17,x18,x19,x20,x21,x22,x23,x24,x25,x26,x27,x28,x29,x30,x31,
                   t0,t1,t2,t3,t4,t5,t6,
                   s0,s1,s2,s3,s4,s5,s6,s7,s8,s9,s10,s11,
                   a0,a1,a2,a3,a4,a5,a6,a7},
  morekeywords=[3]{CSR_CVM_CXT_SCRATCH,CSR_CVM_CXT_SOURCE,CSR_CVM_CXT_TARGET,
                   CSR_CEPC,CSR_CVMID,CSR_CSCRATCH,
                   CCLIC_CVMID_ON_HART,
                   CTX_SAVED_PC,CTX_SAVED_PTBR,
                   HARTID_MIRROR,DST_TARGET_PC,
                   CEPC,CVMID,satp,cepc},
  morekeywords=[4]{0,3,0*8,5*8,0x03040000,1f},
  sensitive=true,
  morecomment=[l]{//},
  morecomment=[l]{\#},
  morecomment=[s]{/*}{*/},
  moredelim=[is][{\bfseries\color[HTML]{B80042}}]{|}{|},
}
\lstdefinelanguage{TLA}{
  morekeywords=[1]{MODULE,EXTENDS,CONSTANTS,CONSTANT,ASSUME,VARIABLES,VARIABLE,
                   UNCHANGED,ENABLED,CHOOSE,TRUE,FALSE,
                   Nat,Int,Integers,Naturals,Reals,Real,Sequences,Seq,
                   FiniteSets,Bags,TLC,
                   LET,IN,IF,THEN,ELSE,CASE,OTHER,
                   EXCEPT,DOMAIN,SUBSET,UNION,INSTANCE,LOCAL,WITH,
                   Cardinality,Len,Append,Head,Tail,SubSeq,SelectSeq,
                   THEOREM,LEMMA,PROOF,QED,RECURSIVE,BY,DEF,SUFFICES},
  morekeywords=[2]{Init,Next,Spec,TypeOK,vars,
                   CCALL,SetTarget,VMRUN,SaveContext,RestoreContext,
                   VMRUN_Gate,SourceAuth,NoPrivEsc,TrampolineSPC,ValidCVMID,
                   ContextPCValid,CEPCReadyForVMRUN,SafetyInvariant,
                   MemoryIsolation,CFI,DST_Immutable,ContextIntegrity,
                   StateConsistency,TrampolineExclusive,VMRUNTargetInDomain,
                   domain_range_def},
  otherkeywords={==,|->,/\\,\\/,\\in,\\notin,\\A,\\E,\\cup,\\cap,\\subseteq},
  sensitive=true,
  morecomment=[s]{(*}{*)},
  morestring=[b]"
}
\lstdefinestyle{trampolineasm}{
  language=Trampoline,
  basicstyle=\fontencoding{T1}\ttfamily\scriptsize,
  basewidth=0.5em,
  columns=fixed,
  keepspaces=true,
  showstringspaces=false,
  tabsize=2,
  breaklines=true,
  breakatwhitespace=true,
  breakindent=10pt,
  postbreak=\mbox{\textcolor{gray}{$\hookrightarrow$}\space},
  numbers=none,
  xleftmargin=11pt,
  framexleftmargin=2pt,
  aboveskip=0pt,
  belowskip=0pt,
  frame=none,
  escapeinside={<@}{@>},
  keywordstyle=[1]\color[HTML]{0000FF},
  keywordstyle=[2]\color{black},
  keywordstyle=[3]\color[HTML]{1A177D},
  keywordstyle=[4]\color[HTML]{666666},
  commentstyle=\color[HTML]{408080}
}
\usetikzlibrary{tikzmark}

\newtcblisting{tlacodebox}[1][]{%
  enhanced jigsaw,
  breakable,
  sharp corners,
  colback=gray!7,
  colframe=gray!35,
  boxrule=0.25pt,
  left=2pt,
  right=2pt,
  top=5pt,
  bottom=5pt,
  boxsep=0pt,
  before skip=0pt,
  after skip=6pt,
  pad at break*=1mm,
  extras first={frame hidden=false},
  extras middle={frame hidden=false},
  extras last={frame hidden=false},
  listing only,
  listing options={
    language=TLA,
    basicstyle=\ttfamily\scriptsize,
    columns=fixed,
    numbers=left,
    numberstyle=\tiny\color{gray!50!black},
    numbersep=5pt,
    xleftmargin=12pt,
    framexleftmargin=12pt,
    showstringspaces=false,
    tabsize=4,
    breaklines=true,
    breakatwhitespace=false,
    breakindent=8pt,
    keepspaces=true,
    frame=none,
    #1
  }
}

\usepackage{enumitem}
\usepackage{changepage}
\usepackage{graphicx}

\newcommand*\emptycirc[1][1ex]{\tikz\draw (0,0) circle (#1);} 
\newcommand*\halfcirc[1][1ex]{%
	\begin{tikzpicture}
	\draw[fill] (0,0)-- (90:#1) arc (90:270:#1) -- cycle ;
	\draw (0,0) circle (#1);
	\end{tikzpicture}}
\newcommand*\fullcirc[1][1ex]{\tikz\fill (0,0) circle (#1);} 
\newcommand{\dingcirc}[1]{\raisebox{-0.15ex}{\ding{#1}}}

\newcommand*\circled[1]{\tikz[baseline=(char.base)]{
  \node[shape=circle,draw,inner sep=1pt] (char) {#1};}}

\definecolor{deepblue}{RGB}{0, 0, 139}
\definecolor{tableRuleLight}{HTML}{C7D1DB}
\definecolor{tableRuleMid}{HTML}{9EABB8}
\definecolor{tableRuleStrong}{HTML}{6F8193}
\definecolor{brickred}{HTML}{CB4154}
\newcommand{\brickred}{\color[HTML]{CB4154}}%
\newcolumntype{C}[1]{>{\centering\arraybackslash}p{#1}}

\newcommand{\papertitle}{\textsc{Patronus}}
\newcommand{\UMM}{domain-visor}

\definecolor{maroon}{RGB}{200, 10, 50}
\hypersetup{
    colorlinks=true,
    linkcolor=blue,
    citecolor=maroon,
    urlcolor=magenta
}

\begin{document}
\title{\papertitle{}: Decoupling RISC-V Confidential VMs from the Hypervisor via Secure Domain Resource Management}
\author{\IEEEauthorblockN{Kun Lu and Fengwei Zhang\IEEEauthorrefmark{1}\thanks{\protect\IEEEauthorrefmark{1}Corresponding author.}}
\IEEEauthorblockA{COMPASS Lab, Department of Computer Science and Engineering,\\
Southern University of Science and Technology, China\\
Guangdong Provincial Research Center of Trusted Intelligent Computing Engineering Technology,\\
Southern University of Science and Technology, China\\
12232382@mail.sustech.edu.cn, zhangfw@sustech.edu.cn}}

\maketitle

\begin{abstract}    
The Confidential Virtual Machine (CVM) provides an isolation framework that enables cloud tenants to securely access cloud services, even when the hypervisor is untrusted or potentially compromised.
However, the hypervisor can introduce attack primitives, such as interrupt injection or the abuse of address-space identifiers (ASIDs), since runtime resources remain under its control.

In this paper, we present \papertitle{}, a RISC-V CVM framework that relocates runtime resource management into CVM domains through hardware-software co-design.
Specifically, each CVM is encapsulated within a secure domain with isolated resources and paired with a dedicated \UMM{}, which manages the CVM's resources and handles \textit{vmexit} events.
This approach enables fully independent runtime resource management, eliminating reliance on the hypervisor.
We also design a CVM-aware interrupt controller to ensure that interrupts are isolated and directed to the appropriate CVM, preventing any cross-domain interference.
To support secure domain management, we introduce a Domain Switch Table that separates an isolation layer from a runtime layer to defend against malicious exploitation of the security monitor.
We implement the \papertitle{} prototype on an open-source RISC-V processor, and our evaluation shows only approximately 8\% overhead compared to KVM, while mitigating ten known attack primitives.

\end{abstract}

\section{Introduction}
\label{sec:intro}
Confidential Virtual Machine (CVM) refers to a VM-based~\cite{armccawhitepaper, amdsev, cheng2023intel, li2019protecting, xia2013architecture, zhang2011cloudvisor} Trusted Execution Environment (TEE) that safeguards the confidentiality and integrity of cloud workloads. Compared to process-based TEEs~\cite{bahmani2021cure, brasser2019sanctuary, costan2016intel, feng2021scalable, jia2022hyperenclave, lee2020keystone, timber-v, shen2020occlum}, CVMs offer improved software compatibility and more well-defined interfaces (e.g., \textit{vmexit} and \textit{hypercall})~\cite{chen2007daonity}. In response to the growing demand for secure cloud computing, major vendors and the RISC-V community introduce several CVM solutions: Intel TDX~\cite{cheng2023intel}, AMD's SEV family~\cite{amdsev, SEV2016, SEV-ES}, Arm CCA~\cite{armccawhitepaper}, and RISC-V CoVE~\cite{cove}.

\begin{figure}[t]
    \centering
    \includegraphics[width=0.46\textwidth]{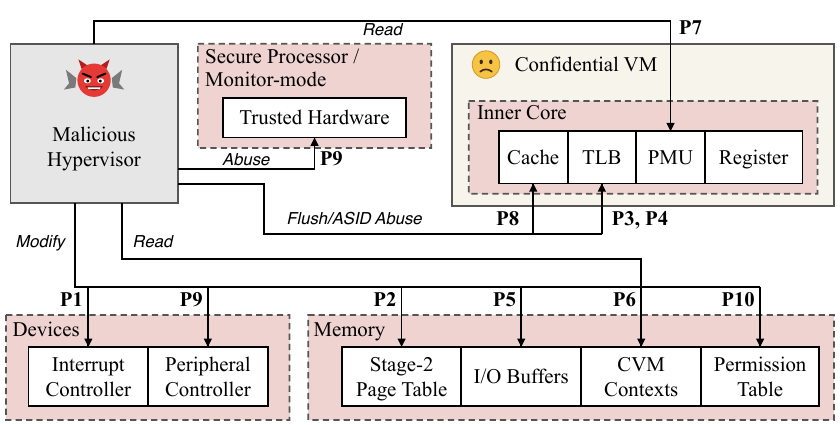}
    \caption{The hypervisor-level attack primitives.}
    \label{fig:attack_primitives}
    \vspace{-10px}
\end{figure}

CVMs utilize hardware-based memory isolation and encryption to establish secure execution environments for sensitive workloads. However, the untrusted hypervisor still manages critical resources such as Translation Lookaside Buffers (TLBs), caches, and interrupts. This architectural reliance introduces potential vulnerabilities, as a malicious hypervisor can exploit these resources to undermine the confidentiality and integrity of CVMs~\cite{WESEE,schlüter2024heckler,hetzelt2017security,sev_io_cve,li2021crossline,TLB_poisoning,li2021cipherleaks,li2022systematic,wang2023pwrleak,Zhang2023Cachewarp,wilke2023sevstep,counterseveillance,badaml,RMPocalypse2025,close_look_rmp,TDXRay,SNPeek}.
To understand the scope of this threat, we investigate the attack primitives available to the untrusted hypervisor and categorize them into 10 distinct types, as shown in Figure~\ref{fig:attack_primitives}, each corresponding to a specific aspect of resource management that can be exploited for adversarial purposes.

\begin{enumerate}[leftmargin=1.5em, labelsep=0.2em, itemsep=0.05em, parsep=0pt, label=\textbf{P\arabic*:}, align=left]
\item \textbf{Interrupt Injection.} The hypervisor can arbitrarily configure the interrupt controller~\cite{wilke2023sevstep, tdxdown, tdxploit, aexnstep, mstep} and inject interrupts into a CVM. Prior attacks such as WeSee~\cite{WESEE} and Heckler~\cite{schlüter2024heckler} demonstrate that software-generated interrupts can alter the control and data flow of CVMs.

\item \textbf{Stage-2 Page Faults.} By manipulating the stage-2 page tables, the hypervisor can trigger translation faults. This primitive enables the hypervisor to infer memory access patterns, facilitating application fingerprinting within the CVM~\cite{hetzelt2017security, sev_io_cve, WESEE, schlüter2024heckler,TDXRay, scase, foundintranslation}.

\item \textbf{ASID Abuse.} Address Space Identifiers (ASIDs) are used to index security-critical hardware states and metadata (e.g., TLB entries, cache lines, and encryption keys). While the \textit{"Security-by-Crash"} principle assumes that incorrect ASID results in a system crash, the CrossLine attack~\cite{li2021crossline, asid-cve} shows that adversaries can exploit ASID mismanagement to leak sensitive CVM data.

\item \textbf{TLB Flush.} The hypervisor controls TLB flush operations during vCPU scheduling. For example, a TLB flush is required to maintain isolation when switching between Virtual Machine Control Blocks (VMCBs) with the same ASID on the same logical core. However, a malicious hypervisor can intentionally flush TLB entries to assist in constructing advanced attacks~\cite{li2021crossline, TLB_poisoning}.

\item \textbf{Unprotected I/O.} Most CVM implementations use a bounce buffer called Software I/O Translation Lookaside Buffer (SWIOTLB) between the hypervisor and the CVM for I/O data exchange. This shared memory model enables the hypervisor to observe or tamper with I/O traffic~\cite{sev_io_cve, leafblower}.

\item \textbf{CVM Context Manipulation.} The hypervisor retains the privilege to access the execution context of CVMs. The CipherLeaks attacks~\cite{li2021cipherleaks, li2022systematic, yan2025relocatevote, ciphersteal, shadows, heracles} exploit this primitive to monitor ciphertext changes in the CVM's memory, enabling the construction of plaintext-ciphertext dictionaries.

\item \textbf{PMU Leak.} The Performance Monitor Unit (PMU) records low-level microarchitectural event data, which the hypervisor can abuse to infer the internal behavior of a CVM. Prior works~\cite{wang2023pwrleak, counterseveillance} show that PMU-based monitoring enables precise control-flow inference or single-stepping.

\item \textbf{Cache Flush.} The hypervisor can use cache invalidation instructions to forcibly evict cache lines belonging to the CVM, causing it to re-fetch stale or attacker-controlled data from memory. Combined with other primitives, such behavior enables attacks like CacheWarp~\cite{Zhang2023Cachewarp}.

\item \textbf{Firmware Interface Manipulation.} The hypervisor can exploit runtime firmware interfaces~\cite{staleus} (e.g., power management interfaces) to execute malicious code \cite{badaml, aspjailbreak} or circumvent IOMMU protections \cite{power_management, breakfast}.

\item \textbf{Physical Memory Permission Table Manipulation.} The physical memory permission table enforces isolation between the hypervisor and CVMs. RMPocalypse \cite{RMPocalypse2025} shows that overwriting the AMD Reverse Map Table (RMP) during initialization enables unauthorized access to CVM~\cite{fabricked, mior}, while RMP caching in the TLB and cache \cite{close_look_rmp} leak physical address information.
\end{enumerate}

Existing countermeasures against these attack primitives either introduce a \textit{trusted hypervisor} that handles part of the \textit{vmexit} events inside the confidential domain~\cite{cheng2023intel, armccawhitepaper, cubevisor, li2021twinvisor, cove}, or partition physical cores among CVMs to avoid microarchitectural side-channel attacks~\cite{core_gapped_cvm, core-slicing}.
While these designs shrink the attack surface exposed to the hypervisor, they still have the following limitations (\S\ref{sec:limitations}).
\begin{itemize}[topsep=0.2em, itemsep=0.1em, leftmargin=*]
  \item \textit{Residual hypervisor control over CVM resources.}
  Designs exemplified by the trusted hypervisor leave most resource scheduling to the malicious hypervisor and only perform critical security checks themselves.
  \item \textit{Inflexible core scheduling, device sharing, and interrupt isolation.}
  TEEs exemplified by core partitioning give up core scheduling to defend against microarchitectural attacks~\cite{core_gapped_cvm, core-slicing}, and trusted I/O often relies on exclusive device assignment~\cite{sev_trusted_io, tdx_trusted_io}.
  For interrupt handling, the interrupt controller is often still configured by the malicious hypervisor~\cite{schlüter2024heckler, WESEE}.
  \item \textit{Exploitable interfaces of secure processors and security monitors.}
  The AMD Secure Processor, the Intel TDX module, and the security monitor of RISC-V TEEs hold authority over the isolation of every CVM, yet they also carry out the hypervisor's runtime requests.
  Since one such component serves every CVM on the platform, a single flaw exposes all of them.
\end{itemize}

\noindent\textbf{\papertitle.}\hspace{0.3cm}In this paper, we propose \papertitle{}, \textit{a RISC-V CVM framework that fundamentally mitigates attack primitives} by depriving the hypervisor of resource management capabilities.
We revoke the hypervisor's control over resource management: it can neither manage resources nor access those allocated to any CVM.
Instead, we introduce a new paradigm for CVM resource management, where each CVM is encapsulated within a secure domain and paired with its own \textit{\UMM{}}, which provides runtime support and manages resources independently.
This paradigm rests on two principles that overcome the limitations above: \circled{1} runtime-sensitive resources, such as a CVM's stage-2 page table, interrupts, I/O buffers, and execution context, are stripped from the hypervisor; and \circled{2} the security monitor cannot be exploited by the malicious hypervisor at runtime to schedule resources or to break domain isolation.

Maintaining these two principles raises three challenges.

\noindent\textbf{C1: Enforcing Resource Isolation.} 
The hypervisor could still manipulate these resources without strict hardware-enforced isolation, even with the \UMM{} managing resources for its CVM.
To address this, we partition system resources into three categories based on their locations: \textit{memory}, \textit{core}, and \textit{device}.
We then introduce three targeted isolation mechanisms: domain-based memory regions, hardware-based resource tagging, and dedicated device enclaves to ensure each domain possesses verifiably isolated resources (\S\ref{sec:domains}).

\noindent\textbf{C2: Preventing Cross-domain Interrupt Interference.}
Achieving secure interrupt delivery remains a significant challenge in current hardware designs, as conventional interrupt controllers are typically unaware of the context of CVM. 
These controllers can direct interrupts to a physical core but cannot determine which CVM domain is the intended recipient, creating an opening for interrupt-based attacks. 
We propose a \textit{CVM-aware interrupt controller} that recognizes the unique CVM identifier associated with the currently executing context on each core (\S\ref{sec:cclic}).

\noindent\textbf{C3: Moving Domain Switches out of the Security Monitor.}
Every domain switch saves and restores per-domain state, reconfigures memory isolation, and transfers control to another domain, so it must run in a trusted context.
Existing RISC-V TEEs run this logic in the security monitor, where one flaw in the switch path exposes every CVM and each switch costs a trap into monitor-mode.
We therefore decompose domain management into a \textit{policy layer} and an \textit{execution layer} (\S\ref{sec:dst}).
The security monitor writes the policy into the immutable Domain Switch Table at CVM creation, and a secure trampoline enforces it on every runtime switch in hypervisor-mode.

We implement \papertitle{} on a 4-core RocketChip~\cite{rocketchip} generated with Chipyard~\cite{chipyard}, where the security monitor extends OpenSBI~\cite{opensbi} and the CVM-aware interrupt controller joins the SoC as a TileLink~\cite{tilelink} device (\S\ref{sec:software_implementation}, \S\ref{sec:hardware_implementation}).
On a Xilinx VCU118 FPGA~\cite{vcu118}, the hardware extensions add at most 22\% to the flip-flops and LUTs of RocketChip (\S\ref{sec:hardwarecosts}).
\papertitle{} blocks all ten attack primitives in our experiments (\S\ref{sec:security}), and Serval~\cite{serval} verifies that the secure trampoline preserves per-domain memory isolation (\S\ref{sec:secure_trampoline}).
A domain switch takes 1,061 cycles against 1,947 cycles through the security monitor, and IPI latency drops from 1,264 to 280 cycles (\S\ref{sec:microbenchmarks}).
Compared with KVM using kvmtool~\cite{kvmtool}, \papertitle{} keeps the overhead of real-world and I/O workloads below 8\% (\S\ref{sec:realworld}, \S\ref{sec:ioperformance}).
\begin{table*}[t]
  \caption{Comparison with the state-of-the-art CVMs. 
  \textbf{Attack primitives mitigation} indicates the capabilities to defend against the attack primitives used by the hypervisor. 
  \textbf{P1:} Interrupt Injection, 
  \textbf{P2:} Stage-2 Page Fault, 
  \textbf{P3:} ASID Abuse, 
  \textbf{P4:} TLB Flush, 
  \textbf{P5:} Unprotected I/O, 
  \textbf{P6:} CVM Context Manipulation, 
  \textbf{P7:} PMU Leak, 
  \textbf{P8:} Cache Flush.
  \textbf{P9:} Firmware Interface Manipulation,
  \textbf{P10:} Physical Memory Permission Table Manipulation.
  \fullcirc\textbf{:} fully mitigated,
  \halfcirc\textbf{:} partially mitigated,
  \emptycirc\textbf{:} not mitigated.
  \textbf{Performance Overhead} indicates the slowdown of CVM under CPU-intensive and I/O-intensive workloads.}
  \vspace{-5px}
  \renewcommand{\arraystretch}{1.1}
  \centering\resizebox{0.95\textwidth}{!}{
  \setlength{\arrayrulewidth}{0.5pt}
  \setlength{\tabcolsep}{5pt}
  \label{tab:comparison}
  \begin{tabular}{l |l| c| cccccccccc |c| c| c| c}
      \toprule
      \multirow{2}{*}{\textbf{Isolation Method}} & \multirow{2}{*}{\textbf{Framework}}                & \multirow{2}{*}{\textbf{Arch}} & \multicolumn{10}{c|}{\textbf{Attack Primitives Mitigation}}                                                                                                         & \multirow{2}{*}{\makecell{\textbf{Hypervisor-Free}\\\textbf{Management}}} & \multirow{2}{*}{\makecell{\textbf{Runtime}\\\textbf{Rescheduling}}} & \multirow{2}{*}{\textbf{IO Sharing}} & \multirow{2}{*}{\makecell{\textbf{Performance}\\\textbf{Overhead}}} \\
      \cline{4-13}
                                                &                                                     &                                & \textbf{P1}     & \textbf{P2}   & \textbf{P3}     & \textbf{P4}  & \textbf{P5}  & \textbf{P6}   & \textbf{P7} & \textbf{P8} & \textbf{P9} & \textbf{P10}           &                                                                          &                                                                     &                                   &                     \\
      \midrule
      \multirow{3}{*}{Traditional}        &       \textbf{SEV}~\cite{amdsev, SEV2016, SEV-ES}         & x86                            & \emptycirc      & \emptycirc    & \fullcirc       & \fullcirc    & \emptycirc   & \halfcirc     & \emptycirc  & \emptycirc  & \emptycirc  & \emptycirc           & \XSolidBrush                                                               & \Checkmark                                                        & \Checkmark                          & $1\% \sim 12\%$         \\
                                          &       \textbf{CloudVisor-D}~\cite{ExitlessVM}             & x86                            & \emptycirc      & \emptycirc    & \emptycirc      & \emptycirc   & \fullcirc    & \fullcirc     & \emptycirc  & \emptycirc  & \emptycirc  & \fullcirc           & \XSolidBrush                                                               & \Checkmark                                                        & \Checkmark                          & $0\% \sim 5\%$                               \\
                                          &       \textbf{HyperTEE}~\cite{hypertee}                   & RISC-V                         & \emptycirc      & \fullcirc     & \fullcirc       & \emptycirc   & \fullcirc    & \fullcirc     & \emptycirc  & \emptycirc  & \emptycirc  & \fullcirc           & \XSolidBrush                                                               & \Checkmark                                                        & \XSolidBrush                        & $-1\% \sim 49.7\%$                           \\
      \midrule
      \multirow{5}{*}{Untrusted-Trusted}       & \textbf{TDX}~\cite{cheng2023intel}                   & x86                            & \halfcirc       & \emptycirc    & \fullcirc       & \emptycirc   & \emptycirc  & \halfcirc      & \fullcirc   & \emptycirc  & \fullcirc  & \fullcirc          & \XSolidBrush                                                               & \Checkmark                                                        & \Checkmark                          & $2\% \sim 10\%$         \\
                                               & \textbf{CubeVisor}~\cite{cubevisor}                  & Arm                            & \emptycirc      & \fullcirc     & \emptycirc      & \emptycirc   & \emptycirc  & \fullcirc      & \fullcirc   & \emptycirc  & \fullcirc  & \fullcirc          & \XSolidBrush                                                               & \Checkmark                                                        & \Checkmark                          & $2\% \sim 10\%$                              \\
                                               & \textbf{CCA}~\cite{armccawhitepaper}                 & Arm                            & \emptycirc      & \emptycirc    & \emptycirc      & \emptycirc   & \emptycirc  & \fullcirc      & \fullcirc   & \emptycirc  & \fullcirc  & \fullcirc          & \XSolidBrush                                                               & \Checkmark                                                        & \Checkmark                          & $3\% \sim 18\%$ \cite{verificationCCA}       \\
                                               & \textbf{TwinVisor}~\cite{li2021twinvisor}            & Arm                            & \emptycirc      & \emptycirc    & \fullcirc       & \fullcirc    & \emptycirc  & \fullcirc      & \emptycirc  & \emptycirc  & \fullcirc  & \fullcirc          & \XSolidBrush                                                               & \Checkmark                                                        & \Checkmark                          & $1\% \sim 6\%$                               \\
                                               & \textbf{CoVE}~\cite{cove}                            & RISC-V                         & \emptycirc      & \emptycirc    & \fullcirc       & \emptycirc   & \emptycirc  & \fullcirc      & \fullcirc   & \emptycirc  & \fullcirc  & \fullcirc          & \XSolidBrush                                                               & \Checkmark                                                        & \Checkmark                          & None                                         \\
      \midrule
      \multirow{2}{*}{Core-Partitioning}       & \textbf{Core-gapped CVM}~\cite{core_gapped_cvm}      & Arm                            & \emptycirc      & \emptycirc    & \emptycirc      & \fullcirc    & \emptycirc  & \fullcirc      & \fullcirc   & \fullcirc   & \fullcirc  & \fullcirc          & \XSolidBrush                                                               & \XSolidBrush                                                      & \Checkmark                          & $0\% \sim 10\%$                              \\
                                               & \textbf{Core-Slicing}~\cite{core-slicing}            & x86/RISC-V                     & \emptycirc       & \fullcirc     & \fullcirc       & \fullcirc    & \fullcirc   & \fullcirc      & \fullcirc   & \fullcirc  & \emptycirc  & \fullcirc          & \Checkmark                                                                & \XSolidBrush                                                      & \XSolidBrush                        & $0\% \sim 12\%$                              \\
      \midrule
      Per-CVM                 & \textbf{\papertitle} \brickred{(Ours)}                  & RISC-V                         & \fullcirc       & \fullcirc     & \fullcirc       & \fullcirc    & \fullcirc   & \fullcirc      & \fullcirc   & \fullcirc   & \fullcirc   & \fullcirc           & \Checkmark                                                                & \Checkmark                                                        & \Checkmark                          & $0\% \sim 8\%$                               \\
      \bottomrule

    \end{tabular}}
  \vspace{-10px}
\end{table*}

\noindent\textbf{Contributions.} The main contributions of this paper are:
\begin{itemize}[topsep=0.2em, itemsep=0.1em, leftmargin=0.3em]
    \item We deprive CVM's resource management from the hypervisor, introducing the \UMM{} to handle runtime operations within the resource-isolated domain, eliminating hypervisor-level attack primitives.
    \item We develop a CVM-aware interrupt controller that enforces secure interrupt isolation, preventing the hypervisor from interfering with CVM interrupts.  
    \item We design the Domain Switch Table to define resource ownership and offload runtime domain switching to a secure trampoline.
    \item We implement and evaluate \papertitle{} on the RISC-V RocketChip, and the evaluation results show that \papertitle{} mitigates all identified attack primitives with 8\% overhead.
\end{itemize}

\section{Background}

\subsection{RISC-V Virtualization}
\label{sec:riscv_virt}

\noindent
\textbf{H-Extension}.
The RISC-V Hypervisor extension (H-extension) is introduced to support virtualization \cite{riscv_privileged_spec}.
It defines the Hypervisor-extended Supervisor mode (HS-mode) for the hypervisor, which provides a set of hypervisor-extended control registers for trap handling, VM context switching, and virtual memory management. 
Guest OS executes in the Virtualized Supervisor mode (VS-mode) under the control of HS-mode. Machine mode (M-mode) is the highest privilege level, supervising hypervisor execution.\footnote{For readability the rest of this paper refers to U-mode as user-mode and S-mode as kernel-mode. HS-mode is called hypervisor-mode and M-mode is called monitor-mode. VS/VU-mode is called guest-mode.}

\noindent
\textbf{Memory Isolation}. H-extension introduces a two-stage address translation mechanism to enforce memory isolation among VMs.
In the first stage, the guest OS translates Guest Virtual Addresses (GVAs) to Guest Physical Addresses (GPAs) using conventional page tables. The second stage, managed by the hypervisor, translates GPAs to actual Host Physical Addresses (HPAs) via a separate set of hypervisor-managed page tables. 
This hierarchical translation model ensures that guest software cannot directly access HPAs, creating isolated memory space for each VM.
After the two-stage address translation, the hardware checks the Physical Memory Protection (PMP) configuration to ensure physical memory isolation~\cite{riscv_privileged_spec}. 
The M-mode firmware leverages PMP to create protected memory space for the security monitor.

\noindent
\textbf{Interrupt}. RISC-V harts receive interrupts from two controllers: the Core Local Interrupter (CLINT)~\cite{clint} raises software interrupts, which serve as inter-processor interrupts (IPIs), and timer interrupts, and the Platform-Level Interrupt Controller (PLIC)~\cite{plic} delivers device interrupts.
The hypervisor virtualizes them for its VMs.
To inject an interrupt into a VM, the hypervisor writes the \texttt{hvip} register.

\section{Motivation}
\label{sec:motivation}

\subsection{State-of-the-art CVM}
\label{sec:sota_cvm}
\begin{figure} 
  \centering 
  \includegraphics[width=0.47\textwidth]{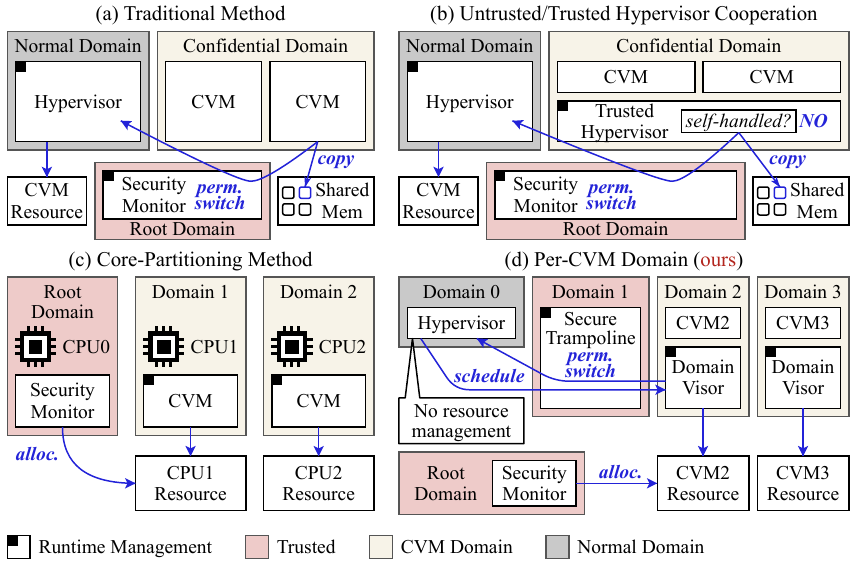}
  \vspace{-5px}
  \caption{The state-of-the-art CVM isolation methods.}
  \label{fig:sota_cvm_method}
  \vspace{-5px}
\end{figure}

We compare \papertitle{} with state-of-the-art CVMs as shown in Table \ref{tab:comparison}.
We categorize existing CVM isolation methods into four types as depicted in Figure \ref{fig:sota_cvm_method}: \textit{Traditional}, \textit{Untrusted-Trusted}, \textit{Core-Partitioning}, and our proposed \textit{Per-CVM} method. 

In traditional CVM architectures, a dedicated secure processor~\cite{amdsp} or a security monitor manages CVM contexts and enforces isolation between CVMs and the untrusted hypervisor.
The hypervisor manages hardware resources for CVMs, including interrupt delivery, I/O emulation, and stage-2 page fault handling.
When a CVM has a request, it places the data in shared memory and performs a permission switch to the hypervisor, which then retrieves the data from shared memory and processes it.

Recent untrusted-trusted architectures like Intel TDX~\cite{cheng2023intel}, ARM CCA~\cite{armccawhitepaper}, CubeVisor~\cite{cubevisor}, TwinVisor~\cite{li2021twinvisor}, and CoVE~\cite{cove} introduce a \textit{trusted hypervisor} layer in the confidential domain to cooperate with the untrusted hypervisor. 
This trusted hypervisor handles some \textit{vmexit} events internally without switching to the untrusted hypervisor, mitigating most attack primitives.
Other \textit{vmexit} events are forwarded to the untrusted hypervisor.

Core-partitioning approaches~\cite{core_gapped_cvm,core-slicing} dedicate one or more physical cores exclusively to a single CVM to enforce strong isolation. By isolating cores, caches, TLBs, and other microarchitectural states, these methods allow each CVM to manage its own runtime resources without hypervisor intervention, with sacrifice of flexibility.

\subsection{Limitations of Current CVMs}
\label{sec:limitations}

\begin{center}
\begin{minipage}{\columnwidth}
  \centering
  \captionof{table}{Runtime resources protected by prior CVMs.}
  \label{tab:residual}
  \renewcommand{\arraystretch}{1.1}
  \resizebox{\columnwidth}{!}{
  \begin{tabular}{l c ccc cccc}
    \toprule
    & \textbf{Device} & \multicolumn{3}{c}{\textbf{Memory}} & \multicolumn{4}{c}{\textbf{Core}} \\
    \cmidrule(lr){2-2} \cmidrule(lr){3-5} \cmidrule(lr){6-9}
    & \makecell{Interrupts\\(\textbf{P1})} & \makecell{Stage-2\\Page Tables\\(\textbf{P2})} & \makecell{I/O\\Buffers\\(\textbf{P5})} & \makecell{CVM\\Contexts\\(\textbf{P6})} & \makecell{ASIDs\\(\textbf{P3})} & \makecell{TLBs\\(\textbf{P4})} & \makecell{PMU\\(\textbf{P7})} & \makecell{Caches\\(\textbf{P8})} \\
    \midrule
    Mitigated & 0/10 & 3/10 & 3/10 & 8/10 & 6/10 & 4/10 & 6/10 & 2/10 \\
    \bottomrule
  \end{tabular}}
\end{minipage}
\end{center}

\noindent\textbf{L1: Residual hypervisor control over CVM resources.}
Traditional and untrusted-trusted CVMs keep the hypervisor as the resource manager of every CVM and add a trusted component, namely the secure processor~\cite{amdsp}, the security monitor~\cite{zhang2011cloudvisor, ExitlessVM} or the trusted hypervisor~\cite{cheng2023intel, li2021twinvisor, cubevisor, cove} (\S\ref{sec:sota_cvm}), that checks whether each operation of the hypervisor preserves isolation.
Such a check decides whether an operation is legal, while the target and the moment of every legal operation remain the hypervisor's choice.
This choice reaches the CVM through the three groups of resources in Figure~\ref{fig:attack_primitives}.

At the device level, the hypervisor decides when each interrupt arrives, so it can single-step the CVM or redirect its control flow (\textbf{P1})~\cite{wilke2023sevstep, schlüter2024heckler}.
In memory, it decides which guest pages are mapped, how I/O passes through bounce buffers and when saved contexts are read, so it observes page-level access patterns, I/O data and the ciphertext of saved contexts (\textbf{P2}, \textbf{P5}, \textbf{P6})~\cite{TDXRay, sev_io_cve, li2021cipherleaks}.
In the core, it assigns ASIDs, flushes TLBs and caches, and reads performance counters, so it can roll back CVM writes and leak microarchitectural state (\textbf{P3}, \textbf{P4}, \textbf{P7}, \textbf{P8})~\cite{Zhang2023Cachewarp, li2021crossline, counterseveillance}.

As a result, the hypervisor observes and alters CVM execution through operations that every check accepts.
Among the ten prior CVM frameworks~\cite{amdsev, ExitlessVM, hypertee, cheng2023intel, cubevisor, armccawhitepaper, li2021twinvisor, cove, core_gapped_cvm, core-slicing}, only TDX partially protects interrupts, two protect caches, and three protect stage-2 page tables and I/O buffers (Table~\ref{tab:residual}).
Eight of them fully protect the saved CVM context, so existing protection covers the state of a CVM and leaves the resources that the hypervisor schedules exposed.
Adding checks to the trusted component therefore leaves each generation of these designs exposed through the resources that the hypervisor still schedules.

\begin{center}
\begin{minipage}{\columnwidth}
  \centering
  \captionof{table}{Isolation versus flexibility.}
  \label{tab:flexibility}
  \renewcommand{\arraystretch}{1.1}
  \resizebox{0.85\columnwidth}{!}{
  \begin{tabular}{l cc cc}
    \toprule
    & \multicolumn{2}{c}{\textbf{Interrupt}} & \multicolumn{2}{c}{\textbf{Flexibility}} \\
    \cmidrule(lr){2-3} \cmidrule(lr){4-5}
    \textbf{Isolation Method} & Isolation & IPI Latency (cycles) &\makecell{Runtime\\Rescheduling} & \makecell{IO\\Sharing} \\
    \midrule
    Traditional       & \XSolidBrush & 1,264        & 3/3 & 2/3 \\
    Untrusted-Trusted & \XSolidBrush & 1,713        & 5/5 & 5/5 \\
    Core-Partitioning & \XSolidBrush & \XSolidBrush & 0/2 & 1/2 \\
    \bottomrule
  \end{tabular}}
\end{minipage}
\end{center}

\noindent\textbf{L2: Inflexible core scheduling, device sharing, and interrupt isolation.}
Existing processors and devices draw isolation boundaries around physical units, so prior designs isolate a resource by dedicating the whole unit to one CVM and pay in flexibility and performance.
For cores, core partitioning pins each CVM to its own cores~\cite{core_gapped_cvm, core-slicing}, and both core-partitioning frameworks give up runtime rescheduling (Table~\ref{tab:flexibility}).
For devices, trusted I/O binds each device to a single CVM~\cite{sev_trusted_io, tdx_trusted_io}, and the cache, interrupt and DRAM controllers outside the core boundary stay under firmware control~\cite{badaml, badram}.
For interrupts, conventional interrupt controllers are configured by the hypervisor and know only the target core of each interrupt, so interrupt delivery stays with the hypervisor under every isolation method.
Routing interrupts and domain switches through privileged software also costs time: in our prototype, an IPI to a CVM through the hypervisor takes 1,264 cycles, and a switch from the hypervisor to a CVM through the security monitor takes 1,947 cycles (\S\ref{sec:microbenchmarks}).

\begin{tcolorbox}[arc=0pt, outer arc=0pt, boxrule=0.5pt, colback=gray!7, colframe=gray!35, left=3pt, right=3pt, top=2pt, bottom=2pt, before skip=4pt, after skip=4pt]
\raggedright\textbf{Principle 1:} Runtime-sensitive resources, such as a CVM's stage-2 page table, interrupts, I/O buffers, and execution context, are stripped from the hypervisor.
\end{tcolorbox}

\begin{center}
\begin{minipage}{\columnwidth}
  \centering
  \includegraphics[width=0.75\columnwidth]{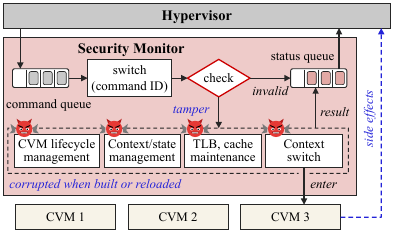}
  \captionof{figure}{Exploitable interface of the trusted component.}
  \label{fig:l3_state}
\end{minipage}
\end{center}

\noindent\textbf{L3: Exploitable interfaces of secure processors and security monitors.}
Each platform relies on one trusted component to build and change the isolation state of all its CVMs, namely the page ownership and the saved CVM contexts (Figure~\ref{fig:l3_state}).
The AMD Secure Processor initializes the RMP that records page ownership, the TDX module maintains the secure EPT and page metadata of every CVM, and the security monitor of RISC-V TEEs configures the PMP and saves domain contexts.
The hypervisor changes this state at runtime through requests to the component, such as moving or blocking pages, initializing the RMP and switching to a CVM, and the component validates each request against the current state before it applies the update.
Attacks on this interface therefore aim at this state and at the operations that change it.
Some choose valid requests for their side effects and expose CVM data or lift a protection through the resulting updates~\cite{heracles, yan2025relocatevote, TDXRay, breakfast}, and others corrupt the state when the component builds or reloads it during RMP initialization or a context switch~\cite{RMPocalypse2025, fabricked, mior, staleus, sailor}.
Vendor advisories add two failures inside this processing: the check misses a condition on the request, or the state changes between the check and the update~\cite{amd_psirt, intel_psirt}.
As a result, the component whose state defines the isolation of every CVM has itself become a target of attacks.

\begin{tcolorbox}[arc=0pt, outer arc=0pt, boxrule=0.5pt, colback=gray!7, colframe=gray!35, left=3pt, right=3pt, top=2pt, bottom=2pt, before skip=4pt, after skip=4pt]
\raggedright\textbf{Principle 2:} The security monitor cannot be exploited by the malicious hypervisor at runtime to schedule resources or to break domain isolation.
\end{tcolorbox}

\section{Overview}
\subsection{Threat Model}
\papertitle{} adopts a threat model consistent with existing CVM frameworks (e.g., AMD SEV~\cite{amdsev}, Intel TDX~\cite{cheng2023intel}, ARM CCA~\cite{armccawhitepaper}, RISC-V CoVE~\cite{cove}).
In this model, the user deploys CVM instances on a public cloud platform, where the cloud service provider (CSP), also referred to as the hypervisor, is considered untrusted or potentially compromised.
We assume the underlying hardware components are bug-free and that verified trusted software (i.e., the security monitor) is loaded via secure boot~\cite{sanctum_bootloader}.
The secure boot process ensures the integrity and authenticity of the security monitor by verifying the digital signatures of the loaded images.
At runtime, the user trusts the \UMM{} running in its designated domain, the device enclaves, the secure trampoline, and the security monitor.
These components collectively constitute the system's TCB.

\noindent\textbf{Attackers' Capabilities:}  
Although the CVMs' memory is isolated from adversaries, they retain control over the entire software stack of the underlying platform.
Specifically, the attacker is assumed to have the following capabilities:
(1) execute arbitrary instructions and access any registers at the hypervisor level;
(2) manage the software stack of the normal VM and host OS, including memory allocation and CPU scheduling;
(3) configure devices outside the confidential domain without restriction; and
(4) launch malicious CVMs.

\noindent\textbf{Out of Scope:} 
Off-chip physical attacks, such as cold-boot~\cite{coldboot}, bus-snooping~\cite{bussnoop, busleak, wiretap, tee-fail, ddrop}, and glitch attacks~\cite{buhren2021one}, are beyond the scope of this paper.
Denial-of-service (DoS) attacks are also excluded from our threat model.

\begin{figure}[t]
  \includegraphics[width=0.47\textwidth]{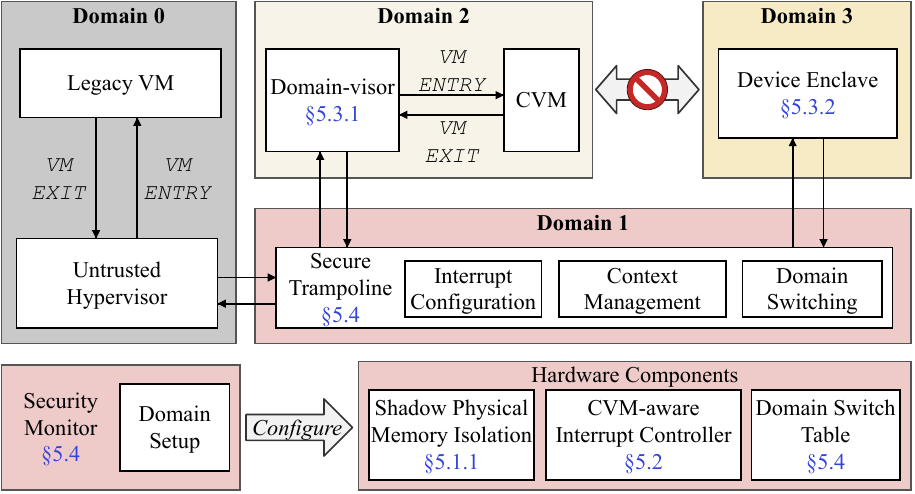}
  \caption{\papertitle{} Architecture.}
  \vspace{-5px}
  \label{fig:UniVisor Framework}
\end{figure}
\subsection{The Architecture of \papertitle{}}

The architecture of \papertitle{} is illustrated in Figure~\ref{fig:UniVisor Framework}.
To overcome insufficient resource isolation (\textbf{L1}), \papertitle{} deprives the hypervisor of resource management and encapsulates it in a separate hardware domain (Domain 0) to prevent it from accessing resources imperative to the CVM (\S\ref{sec:domains}), mitigating powerful attack primitives. Instead, we introduce the dedicated \UMM{} to take the responsibility of hypervisor, allowing the CVM to operate independently within its isolated domain (Domain 2).

To ensure interrupt isolation and management flexibility (\textbf{L2}), \papertitle{} first introduces an independent interrupt controller (\S\ref{sec:cclic}) that operates outside the physical cores.
This controller is designed to be aware of the CVM scheduling within the physical cores, ensuring that interrupts are isolated between the CVM and the hypervisor.
For flexibility, the \UMM{} will cooperate with this controller to enable rescheduling (\S\ref{sec:domain-visor}).
We also introduce a device enclave (Domain 3) to manage peripherals, ensuring that CVMs can securely share the resources (\S\ref{sec:device-enclave}).

To prevent the security monitor from being exploited at runtime (\textbf{L3}), we introduce a policy layer and an execution layer.
The security monitor is only responsible for configuring the resource boundary of the CVM domain during CVM boot.
\papertitle{} introduces a secure trampoline (Domain 1) responsible for the domain switch process. The secure trampoline saves and restores domain contexts and reconfigures runtime resource permissions, as described in \S\ref{sec:dst}.

In the following detailed design, we describe how we introduce three hardware primitives to address the challenges encountered in overcoming these three limitations, respectively: the shadow physical memory protection bank (\S\ref{sec:memory-isolation}), the CVM-aware interrupt controller (\S\ref{sec:cclic}), and the domain switch table (\S\ref{sec:dst}).

\section{Design}
\subsection{Resource Isolation}
\label{sec:domains}
To mitigate the 10 hypervisor-level attack primitives described in \S\ref{sec:intro}, \papertitle{} relocates the resource management authority associated with these primitives from the hypervisor to the \UMM{}.
The challenge is to forbid the access at the hardware level.
We enforce three targeted isolation mechanisms according to the hardware resource locations as shown in Figure \ref{fig:attack_primitives}.

\begin{itemize}[itemsep=0.1em, leftmargin=0.3em, topsep=0.1em]
\item \textbf{Memory:} Stage-2 page tables, CVM contexts, I/O bounce buffers, and platform configuration information (e.g., core number, MMIO address) managed by firmware are located in memory. 
These can be exploited if the hypervisor has permission to access the memory. (\textbf{P2, P5, P6, P9, P10})
\item \textbf{Core:} The TLB, cache, PMU registers, and the physical memory permission table stored in microarchitectural structures are located within the processor cores. 
These can be exploited once the hypervisor is scheduled to execute on the core. (\textbf{P3, P4, P7, P8})
\item \textbf{Device:} The interrupt controller and peripheral controllers are located outside the core and communicate with it via MMIO. 
These can be exploited if the hypervisor controls these devices. (\textbf{P1, P5, P9})
\end{itemize}

\begin{figure}[h]
    \centering
    \includegraphics[width=0.47\textwidth]{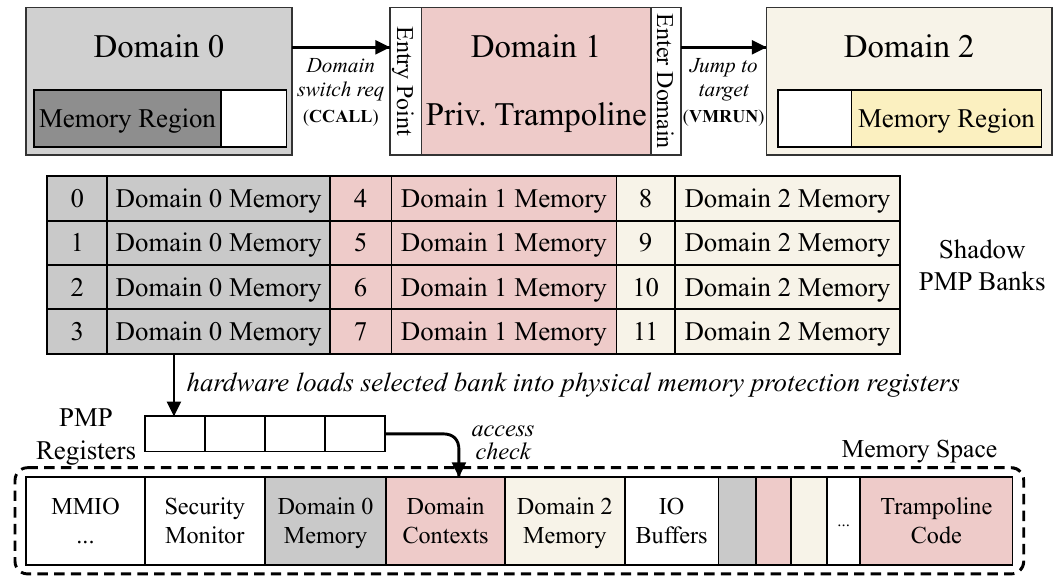}
    \vspace{-5px}
    \caption{Domain Memory Isolation.}
    \label{fig:domain isolation}
\end{figure}

\subsubsection{\textit{Memory Isolation}}
\label{sec:memory-isolation}
A practical physical-memory isolation primitive for \papertitle{} must satisfy four properties that prior mechanisms fail to deliver simultaneously.
\circled{1} It must not rely on hypervisor-managed identifiers such as ASIDs, otherwise it inherits ASID-abuse primitives that allow a malicious hypervisor to reassign or alias a victim's identifier to leak data (\textbf{P3})~\cite{li2021crossline}.
\circled{2} It must not place its permission metadata in DRAM; otherwise, the table is exposed to initialization-time overwrite~\cite{RMPocalypse2025} and to table-cache leakage~\cite{close_look_rmp}, as in AMD SEV-SNP's RMP (\textbf{P10}).
\circled{3} It must be atomic: its instructions must not leak intermediate state or leave traces in the cache~\cite{skyfall}.
\circled{4} It must not delegate the reconfiguration of the per-domain physical memory permissions to the security monitor at runtime~\cite{lee2020keystone, opensbi}.
Properties \circled{1}--\circled{3} are required for resource isolation (\textbf{Principle~1}), and property \circled{4} is required for decoupling the security monitor (\textbf{Principle~2}).

We therefore design a segment-based mechanism, the \textit{Shadow Physical Memory Protection Bank} (Figure~\ref{fig:domain isolation}).
In the CPU's system registers (i.e., RISC-V CSRs), we introduce a domain ID called \texttt{CVMID}, and different CVMs never share the same \texttt{CVMID}.
Correspondingly, each domain owns a bank of contiguous-segment permission entries, kept in monitor-mode privileged registers rather than in DRAM.
A domain switch begins when the source domain executes \texttt{CCALL}, which only requires the hardware to automatically look up the target domain's entries by its domain ID, while the \textit{secure trampoline} (Domain 1, \S\ref{sec:secure_trampoline}) performs the context switch.
The trampoline then executes \texttt{VMRUN} to enter the target CVM's domain; the hardware atomically loads the target domain's bank into the physical-memory protection (PMP) registers before control transfers, distinguishing each domain's physical memory without monitor mediation.

\noindent\textbf{Fine-grained Partitioning Within a Domain.}
Each bank holds four entries, mapped to four contiguous physical-memory segments that together host all CVM-virtualization state, as shown in Figure~\ref{fig:domain isolation}.
The first entry guards a segment governed by a per-domain page-level allocator that exposes a uniform allocation interface for the \UMM{}-managed control structure, including the \UMM{}'s own page tables, the CVM's stage-2 page tables (\textbf{P2}), the per-CVM PMU context (\textbf{P7}), and the virtual-firmware image that the \UMM{} materializes from platform parameters (e.g., firmware versions, MMIO layout, core topology) agreed with the security monitor at boot, so that the CVM never consults the hypervisor or platform firmware at runtime (\textbf{P9})~\cite{badaml}.
The second entry guards the I/O bounce buffer used to ferry data to the device enclave (\S\ref{sec:device-enclave}) (\textbf{P5}).
The third entry guards the per-CVM interrupt-controller context for the CVM-aware interrupt controller (\S\ref{sec:cclic}) (\textbf{P1}).
The fourth entry guards a segment reserved for direct device passthrough.
The page-level allocator within the first segment further subdivides at page granularity to satisfy each control-structure within the domain.

\noindent\textbf{Bank Tamper-Resistance.}
Bank entries reside in monitor-mode privileged registers and are read or written exclusively through privileged register-access instructions (e.g., \texttt{csrrw})~\cite{riscv_privileged_spec}; any write attempt issued from a less privileged level, whether by the hypervisor, a \UMM{}, or even the secure trampoline, fails the privilege check and traps into the security monitor, so a malicious hypervisor cannot redirect a victim domain's bank to expose its memory (\textbf{P10}).
The security monitor configures each bank only once, during CVM creation, and the bank remains immutable for the lifetime of the CVM.

\subsubsection{\textit{Core Tagging}}
TLBs, caches, and PMU registers are shared among domains executing on the same core, creating a side-channel surface if entries from different CVMs coexist without distinction (\textbf{P3, P4, P7, P8})~\cite{li2021crossline, TLB_poisoning, counterseveillance, Zhang2023Cachewarp}.
We add a \texttt{CVMID} field to the metadata tag of each TLB and cache entry; when TLB and cache entries are filled, the hardware automatically copies the \texttt{CVMID} from the CSR into the entries.

On a TLB miss, the page table walker receives \texttt{CVMID} from the CSR module and attaches it to the newly filled entry.
On every subsequent TLB lookup, the hardware compares the entry's \texttt{CVMID} against the current domain's \texttt{CVMID} and treats a mismatch as a miss, so a domain cannot consume TLB entries installed by another domain (\textbf{P3}).
Both TLB and cache flush operations are however scoped by \texttt{CVMID}: an invalidation instruction affects only entries tagged with the issuing domain's \texttt{CVMID}, preventing the hypervisor from evicting a victim CVM's entries (\textbf{P4, P8}).
Because the CVMID tag compare for TLBs runs in parallel with the address-tag match, it adds no latency to the hit path.
For the special Domain 1 (with \texttt{Tagging} disabled, \S\ref{sec:dst}), cache hits are allowed without checking the \texttt{CVMID}, because it needs to copy the I/O bounce buffers at runtime.

PMU registers lack a tagging mechanism, so the secure trampoline saves the selected PMU state to its protected memory before yielding the core (\textbf{P7}).

\subsubsection{\textit{Device Isolation}}
Device isolation addresses two classes of off-core resources in parallel: I/O peripherals and the interrupt controller.
\textit{For I/O peripherals}, we assign each peripheral's MMIO region to a dedicated device enclave via the same Shadow PMP Bank mechanism, so neither the hypervisor nor other CVMs can access it; the \UMM{} then proxies CVM I/O requests through these enclaves (\S\ref{sec:device-enclave}) (\textbf{P5}).
\textit{For the interrupt controller}, its MMIO region cannot be fully removed from the hypervisor because the hypervisor requires timer and IPI delivery for its own operation, so we introduce a CVM-aware interrupt controller that delivers per-CVM interrupts without involving the hypervisor (\S\ref{sec:cclic}) (\textbf{P1}).

Platform controllers such as DRAM and cache are configured by early firmware and remain writable thereafter; a malicious configuration (e.g., SPD tampering) can cause silent data corruption~\cite{badram} (\textbf{P9}).
The security monitor therefore programs and locks these controllers at boot.

\subsection{Per-CVM Interrupt Isolation}
\label{sec:cclic}

\papertitle{} transfers interrupt-handling responsibilities from the hypervisor to the \UMM{}, thereby mitigating the risk of interrupt injection attacks \cite{WESEE,schlüter2024heckler,tdxdown}. 
However, the conventional interrupt controller remains essential for the normal operation of the hypervisor and cannot be directly shared among multiple \UMM{}s.
To address this, we propose an independent interrupt controller that ensures each CVM receives only its designated interrupts without conflict. 
The main challenge is that the interrupt controller resides on the system bus and identifies targets only by \texttt{Core ID}, without any notion of CVMs~\cite{clint, plic}.
Our \textit{key insight} is to leverage the secure trampoline (\S\ref{sec:secure_trampoline}). 
As an unbypassable intermediary for CVM scheduling, the trampoline inherently knows the binding between a \texttt{Core ID} and the \texttt{CVMID} currently running on it. 
Consequently, the trampoline records the current \texttt{Core-CVM} mapping during each scheduling event, ensuring accurate and conflict-free interrupt delivery.

\begin{figure}[t]
  \includegraphics[width=0.46\textwidth]{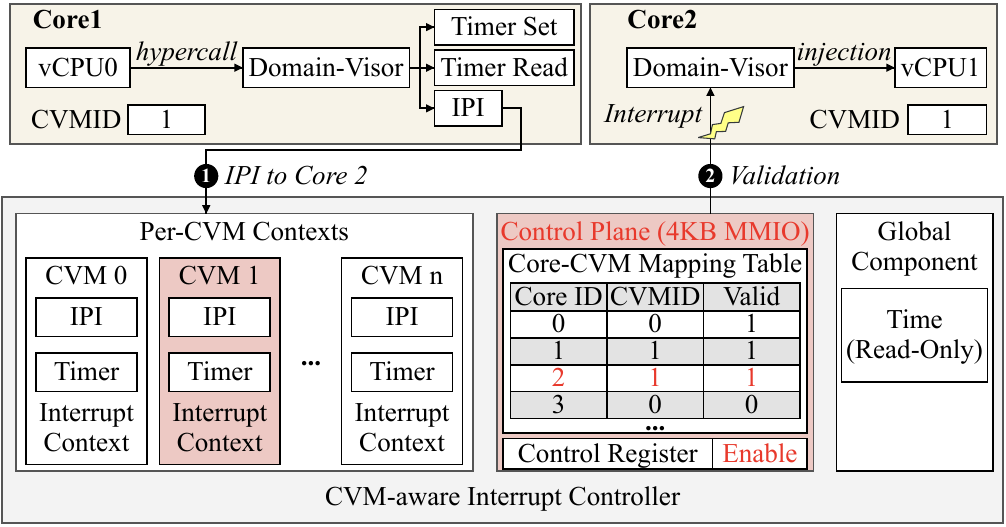}
  \caption{CVM-aware Interrupt Controller.}
  \label{fig:cclic}
  \vspace{-10px}
\end{figure}

\noindent
\textbf{CVM-aware Interrupt Controller.}  
As shown in Figure~\ref{fig:cclic}, the CVM-aware interrupt controller maintains a \textit{Control Plane} that the secure trampoline uses to update the binding between \texttt{Core ID} and \texttt{CVMID}.
This control plane is implemented as a 4KB-MMIO region, accessible exclusively to the secure trampoline.
During a domain switch, the secure trampoline registers the target domain's \texttt{CVMID} to the current core and then sets the control register to enable the usage of the CVM-aware interrupt controller.

For interrupt handling, the \UMM{} interacts with the CVM-aware interrupt controller through MMIO regions to configure the interrupt context for the current CVM.
The controller maintains dedicated MMIO regions for each CVM, referred to as \texttt{Per-domain Context}.
Only the \UMM{} associated with the corresponding \texttt{CVMID} can access its own \texttt{Per-domain Context}, while other \UMM{}s and the hypervisor are denied access.
This isolation is enforced by the hardware memory protection mechanism, specified by the \textit{Shadow Physical Memory Protection Bank} during the domain switching.
For example, when attempting to launch an IPI, the \UMM{} specifies the target core by writing IPI metadata into its own interrupt context (\dingcirc{202}).
Before delivery, the \textit{Control Plane} verifies whether the target core is bound to the correct \texttt{CVMID} (\dingcirc{203}).

\subsection{Resource Management Flexibility}
We also enable the \UMM{} to achieve secure scheduling (\S\ref{sec:domain-visor}) and I/O device sharing (\S\ref{sec:device-enclave}).
\subsubsection{\textit{Secure Scheduling}}
\label{sec:domain-visor}
\papertitle{} preserves periodic rescheduling as a means to share physical cores across CVMs, but shifts the decision to the \UMM{}.
The \UMM{} services each timer interrupt via an isolated MMIO region of the CVM-aware interrupt controller (\S\ref{sec:cclic}), so the hypervisor cannot maliciously reconfigure the timer to induce single-step attacks~\cite{wilke2023sevstep, tdxdown, tdxploit}.

Upon a timer interrupt, the CVM triggers a \textit{vmexit} to its \UMM{}.
The \UMM{} samples the trusted timestamp from the CVM-aware interrupt controller and checks the elapsed interval $\Delta t$ since the last rescheduling event.
If $\Delta t < T_{\min}$, where $T_{\min}$ is the configured minimum rescheduling window, the \UMM{} postpones rescheduling and resumes CVM execution immediately.
To further detect single-instruction trap patterns, the \UMM{} additionally reads the hardware instruction-retired counter (e.g., \texttt{instret} CSR on RISC-V~\cite{riscv_unprivileged_spec}); if only one instruction has retired since the last interrupt, the \UMM{} suppresses \texttt{CCALL} to the hypervisor domain and returns directly to the CVM.

\subsubsection{\textit{Device Enclave}}
\label{sec:device-enclave}
As described earlier, we “slice” most hardware resources to establish isolated interaction channels for each \UMM{}. 
However, applying this “slicing” strategy to peripherals is impractical because these devices are inherently shared among all CVMs.
To address this, we introduce the \textit{device enclave}, a dedicated domain for a single peripheral's driver.  
Each CVM interacts with the peripheral exclusively through its corresponding device enclave. 
Within each enclave, a contiguous memory region hosts non-overlapping I/O bounce buffers, one per CVM, ensuring strict data isolation.
Critically, the untrusted hypervisor is denied access to device enclaves, preventing it from tampering with or issuing malicious I/O.
\begin{figure}[t]
  \includegraphics[width=0.47\textwidth]{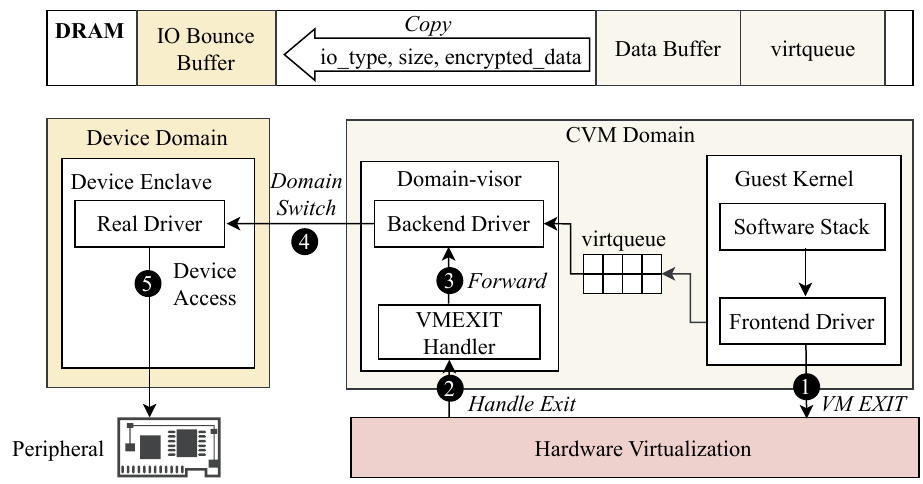}
  \caption{Device Enclave Workflow.}
  \label{fig:device_enclave}
  \vspace{-10px}
\end{figure}

\begin{figure*}[t]
  \centering
  \includegraphics[width=0.88\textwidth]{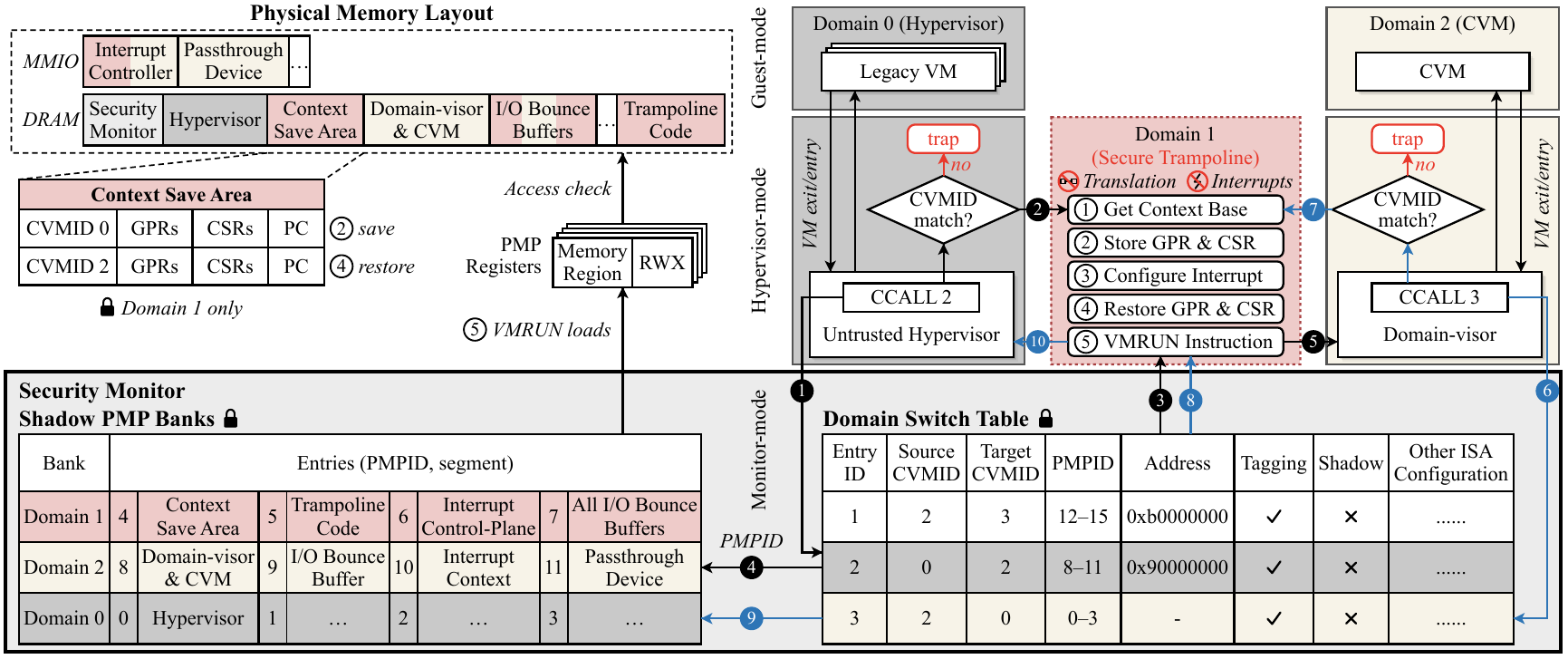}
  \caption{Domain Switch Table Architecture.
 {\ding{202}}–{\ding{206}} illustrate the domain switch from the hypervisor (Domain 0) to CVM (Domain 2),  
while \textcolor[HTML]{2E75B6}{{\ding{207}}–{\ding{211}}} depict the switch back from the CVM to the hypervisor.}
  \label{fig:Domain Switch Table}
  \vspace{-10px}
\end{figure*}

The I/O handling workflow is depicted in Figure~\ref{fig:device_enclave}. 
When a CVM's frontend driver issues a \textit{virtio} request (\dingcirc{202}), it is first trapped by the \UMM{} (\dingcirc{203}). 
The \UMM{} then parses the descriptor from the \texttt{virtqueue}~\cite{virtio}, copies the data into the CVM's dedicated I/O bounce buffer, and encrypts it using AES (\ding{204}). 
Additionally, the head of the buffer is populated with metadata specifying the request type and size. 
Subsequently, the \UMM{} switches execution to the device enclave (\dingcirc{205}), which reads the request from the bounce buffer and interacts with the corresponding peripheral to complete the I/O operation (\dingcirc{206}).
IOPMP~\cite{iopmp} can be used to defend against unauthorized DMA accesses.

\subsection{Domain Management}
\label{sec:dst}

While \papertitle{} effectively eliminates hypervisor-level attack primitives, the hypervisor can still exploit the security monitor at runtime to break domain isolation or schedule resources (\textbf{L3}).
Domain management is inherently responsible for domain switches, each of which saves and restores per-domain microarchitectural state, reconfigures the hardware memory isolation, and transfers control to a different execution context.
If this logic is abused, the domain resource isolation in \S\ref{sec:domains} becomes completely ineffective.
This logic must therefore execute in a trusted context.

To reduce both the attack surface and the performance cost, \papertitle{} decomposes domain management into two cooperating runtime mechanisms.
\begin{itemize}[itemsep=0.1em, leftmargin=0.3em, topsep=0.1em]
\item \textbf{Policy Layer:} The Domain Switch Table provides a hardware-enforced, immutable definition of which domains may transfer execution to which other domains.
\item \textbf{Execution Layer:} The secure trampoline is a minimal trusted domain that mediates every switch according to the table's policy, without trapping to monitor-mode.
We then formally verify that the trampoline's implementation correctly enforces the table's policy.
\end{itemize}

\noindent
\textbf{Domain Switch Table and Security Monitor.}
The Domain Switch Table is the policy layer of domain management: a hardware structure that statically defines every permitted domain-to-domain transition.
Because it governs all cross-domain control flow, it is security-critical hardware.
The security monitor initializes the table entries during CVM creation, defining the allowed switching paths: hypervisor$\rightarrow$CVM, CVM$\rightarrow$hypervisor, CVM$\rightarrow$device enclave, and device enclave$\rightarrow$CVM, and the entries remain immutable until the CVM is destroyed or crashed.
The table resides in monitor-mode privileged registers; only the security monitor can install or modify entries, and the secure trampoline has no write access to the table.
Any modification attempt from the hypervisor, CVM, or \UMM{} triggers an invalid-instruction exception, trapping into the security monitor.
As illustrated in Figure~\ref{fig:Domain Switch Table}, each table entry contains:

\begin{enumerate}[leftmargin=1em, itemsep=0.05em, parsep=0pt, topsep=0.5em, label=\arabic*.]
  \item \textbf{Entry ID}: A unique identifier used by the \UMM{} or hypervisor to invoke the domain switch. The security monitor ensures no conflicts or reuse.
  \item \textbf{Source CVMID} and \textbf{Target CVMID}: Together they prevent unauthorized or forged transitions between domains; a mismatched \texttt{Source CVMID} traps (Figure~\ref{fig:Domain Switch Table}).
  \item \textbf{PMPID}: Identifies the target domain's entries in the \textit{Shadow Physical Memory Protection Bank}, which records domain-specific physical memory permissions.
  \item \textbf{Address}: The target domain's entry point, used unless overwritten by a restored CVM context.
  \item \textbf{Tagging}: Indicates whether TLB and cache entries should be tagged with the \texttt{CVMID} (\S\ref{sec:domains}).
  \item \textbf{Shadow}: Grants the privilege to execute \texttt{VMRUN}; only the secure trampoline holds this capability (\S\ref{sec:secure_trampoline}).
  \item \textbf{ISA-specific settings}: Controls for the target domain (e.g., whether the WFI instruction is enabled).
\end{enumerate}
The Domain Switch Table thus defines \textit{which} transitions are permitted. To enforce this policy at runtime, \papertitle{} introduces the secure trampoline as the mandatory execution path for every domain switch.

\begin{figure}[t]
\captionsetup{type=lstlisting,position=below}
\begin{tcolorbox}[
  enhanced,
  sharp corners,
  colback=gray!7,
  colframe=gray!35,
  boxrule=0.25pt,
  left=1pt,
  right=2pt,
  top=5pt,
  bottom=5pt,
  boxsep=0pt
]
\begin{lstlisting}[style=trampolineasm]
|trampoline_start:|
<@\llap{\smash{\small\dingcirc{172}}\hspace{2.5pt}}@>	csrw CSR_CSCRATCH, sp         #save the original sp
	csrr sp, CSR_CVM_CXT_SOURCE   #get domain context source
<@\llap{\smash{\small\dingcirc{173}}\hspace{2.5pt}}@>	sd   x0, 0*8(sp)              #save general registers
	...
	csrr t0, cepc                 #save return pc
	sd   t0, CTX_SAVED_PC(sp)     #store to context area
	csrr t0, satp                 #save system registers
	sd   t0, CTX_SAVED_PTBR(sp)   #store to context area
  ...
<@\llap{\smash{\small\dingcirc{174}}\hspace{2.5pt}}@>	csrr t0, CVMID                #get current CVMID
	csrr t1, HARTID_MIRROR        #get current hartid
	slli t1, t1, 3                #hartid * 8
	li   t2, 0x03040000           #cvm-aware interrupt ctrl
	add  t2, t2, t1               #cvm_on_hart[hartid] addr
	sd   t0, 0(t2)                #cvm_on_hart[hartid]=cvmid
<@\llap{\smash{\small\dingcirc{175}}\hspace{2.5pt}}@>	csrr sp, CSR_CVM_CXT_TARGET   #get domain context target
	ld   sp, CTX_SAVED_PC(sp)     #load saved pc from context
	bnez t0, 1f                   #if context.pc != 0, skip
	csrr t0, DST_TARGET_PC        #set pc = DST entry point
|1:|	csrw CEPC, t0               #else pc = saved context
	...                           #restore target registers
	ld   x5, 5*8(sp)              #restore t0
	csrr x2, CSR_CSCRATCH         #restore sp
<@\llap{\smash{\small\dingcirc{176}}\hspace{2.5pt}}@>	vmrun                         #enter target domain
\end{lstlisting}
\end{tcolorbox}
\caption{Secure trampoline logic.}
\label{lst:trampoline}
\vspace{-10px}
\end{figure}

\noindent
\textbf{Secure Trampoline.}
\label{sec:secure_trampoline}
Where the Domain Switch Table defines the policy, the secure trampoline enforces it by executing every actual switch.
To enable this without trapping to the security monitor, \papertitle{} introduces two new instructions: \texttt{CCALL} and \texttt{VMRUN}.
The hypervisor or \UMM{} issues a \texttt{CCALL} with a specific \texttt{Entry ID} to request a domain switch.
The hardware first verifies that the provided \texttt{Entry ID} exists and that the invoking domain's \texttt{CVMID} matches the \texttt{Source CVMID} in the Domain Switch Table.
Any mismatch or forged \texttt{Entry ID} traps to the security monitor.
Upon successful verification, control passes to the secure trampoline (\dingcirc{202}--\dingcirc{203}).

Figure~\ref{fig:Domain Switch Table} and Listing~\ref{lst:trampoline} show the trampoline body, organized as five security-driven phases.
\circled{1} \textbf{Context-base fetch.} The trampoline first reads the context-base register \texttt{CSR\_CVM\_CXT\_SOURCE}, which \texttt{CCALL} sets to the base address of the source CVM's context.
\circled{2} \textbf{Source-context save.}
Before any target state is touched, the trampoline saves the caller's general-purpose and system registers into a per-domain context region.
The region is indexed by the source \texttt{CVMID} and is reachable only by the trampoline and the security monitor, so neither the caller, the hypervisor, nor any other CVM can later inspect or tamper with the saved state.
\circled{3} \textbf{Core-to-CVM rebinding.}
The trampoline then rebinds the running core to the target \texttt{CVMID} on the CVM-aware interrupt controller (\S\ref{sec:cclic}).
Because this binding is updated exclusively by the trampoline via a privileged control-plane interface that the hypervisor cannot reach, the hypervisor cannot forge the binding to deliver interrupts intended for another tenant to itself or to a co-resident CVM.
\circled{4} \textbf{Target-context restore.}
Finally, the trampoline restores the target's saved registers and selects the resume PC: an already-running CVM resumes from its protected saved PC, while a fresh launch enters at the address declared for that CVM in the Domain Switch Table.

\circled{5} \textbf{VMRUN.} The trampoline then executes \texttt{VMRUN}, which atomically loads the target domain's bank into the physical-memory protection registers (\dingcirc{204}--\dingcirc{205}), before transferring control to the target domain's entry point (\dingcirc{206}).
When switching back (e.g., CVM$\rightarrow$hypervisor), the secure trampoline performs the same save/restore procedure (\textcolor[HTML]{2E75B6}{\dingcirc{207}--\dingcirc{211}}).
During the switch window between \texttt{CCALL} and \texttt{VMRUN}, the hardware disables address translation and interrupt delivery to protect the trampoline's intermediate execution state.

We use Serval~\cite{serval} to symbolically verify that, paired with \texttt{CCALL} and \texttt{VMRUN}, the trampoline preserves per-domain memory isolation and mediates every cross-domain control transfer to a target authorized by the Domain Switch Table.

\section{Implementation}

\subsection{Software Implementation}
\label{sec:software_implementation}

\noindent
\textbf{Domain-visor VMEXIT Handling.}
All \textit{vmexit} events originating from the CVM's guest kernel are trapped to its \UMM{}, where a handler dispatches each event to the appropriate function according to its exit reason.
These events arise primarily from three sources: \textit{hypercalls}, \textit{stage-2 page faults}, and \textit{interrupts}. 
\circled{1} A \textit{hypercall} represents a CVM request to access underlying hardware, such as configuring a timer interrupt or modifying the core state~\cite{riscv-sbi}. 
The \UMM{} services these requests by interacting with the hardware via MMIO or modifying its maintained state for the CVM (e.g., running, sleeping). 
\circled{2} \textit{Stage-2 page faults} occur mainly due to \texttt{virtio} emulation, as guest accesses to emulated device MMIO regions are trapped. 
The \UMM{} follows the \texttt{virtio backend} protocol~\cite{virtio} to emulate these operations, translating them into actual I/O requests directed to the device enclaves that manage the corresponding physical device drivers.
\circled{3} \textit{Interrupts}, including timer interrupts and Inter-Processor Interrupts (IPIs), are handled by the \UMM{} through the CVM-aware interrupt controller (\S\ref{sec:cclic}). 
Device-generated interrupts are managed by the respective device enclave, with the \UMM{} coordinating all cross-domain interactions.

\begin{figure}[t]
  \includegraphics[width=0.48\textwidth]{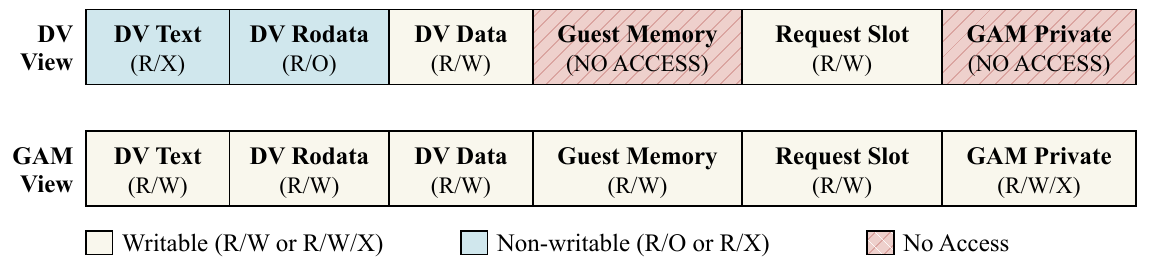}
  \caption{Memory Views of the Domain-Visor and the Guest Memory Accessor.}
  \label{fig:memory_views}
  \vspace{-10px}
\end{figure}

\noindent
\textbf{TCB Split.}
The \UMM{} is a monolithic manager that holds every runtime resource of its CVM, and the security monitor measures its image at CVM creation.
Measurement alone, however, does not prevent a malicious guest program from exploiting a \UMM{} bug through the \textit{vmexit} interface to attack the guest's own memory.
We therefore split the \UMM{} into two parts, in the spirit of decoupling isolation from monitoring logic~\cite{cokemon}: \circled{1} the resource-management code and \circled{2} the \textit{Guest Memory Accessor} (GAM), a small verified Rust component that performs every guest-memory access.
Figure~\ref{fig:memory_views} shows the two memory views.
The \UMM{} enables paging at boot and never modifies its page table afterward; its text is executable but non-writable (R/X) and its rodata is read-only (R/O), so its code and constants remain intact even when a guest triggers a memory-safety bug, while guest memory and the GAM's private memory are not mapped at all.
The GAM instead runs with bare physical addressing and can read and write the entire guest memory.
To access guest memory, the \UMM{} writes the request (address, size, and operation) into a shared \textit{request slot} and switches to the GAM, which reads the request from the slot, performs the access, and returns.

\subsection{Hardware Implementation}
\label{sec:hardware_implementation}

\noindent
\textbf{Domain Switch Table.}  
We allocate a contiguous Control and Status Register (CSR) address space~\cite{riscv_privileged_spec} to implement the domain switch table.
During CVM creation, the security monitor initializes the table entries using \texttt{csrrw} instructions.
Because the table resides in monitor-mode CSR registers, it is inaccessible to software running in hypervisor-mode, including the hypervisor and domain-visor, and read-only to the secure trampoline.
The \textit{Shadow Physical Memory Protection Bank} is implemented as a register array whose rows \texttt{VMRUN} indexes by \texttt{PMPID}.
Each row stores the start address, end address, and \texttt{RWX} permission bits for a specific memory region, and \texttt{VMRUN} loads the indexed rows into the PMP registers.

\noindent
\textbf{CVM-aware Interrupt Controller.}
We integrate the CVM-aware interrupt controller into the SoC \texttt{control bus} as a TileLink~\cite{tilelink} device, following the device integration model of RocketChip's CLINT~\cite{clint} and PLIC~\cite{plic} modules.
Each CVM owns a private slice of MMIO registers for independent per-CVM events, while the control-plane region is reserved for the secure trampoline.

\section{Security Analysis}
  \label{sec:security}    

\subsection{Defense Against Attack Primitives}
In this section, we demonstrate \papertitle{}'s capability to defend against the known attack primitives originating from the untrusted hypervisor, as summarized in Table~\ref{tab:security}.
For each primitive, we deploy an attacker in Domain 0 that attempts to access or tamper with a victim CVM's respective runtime resources.
Our experiments confirm that \papertitle{} blocks all ten primitives, and concrete case studies are presented at Appendix~\ref{sec:repro}.

\begin{table}[t]
  \renewcommand{\arraystretch}{1.1}
  \centering
  \resizebox{0.48\textwidth}{!}{
  \begin{tabular}{l c| l}
    \toprule
    \multicolumn{2}{c|}{\raisebox{0.3ex}[0pt][0pt]{\textbf{Attack Primitives}}} & \multirow{2}{*}{\textbf{Defense}} \\ \cline{1-2}
    \raisebox{-0.4ex}[0pt][6pt]{\textbf{Name}} & \raisebox{-0.4ex}[0pt][6pt]{\textbf{Resource Position}} & \\
    \hline
 P1. Interrupt Injection  & Interrupt Controller & \ding{202} \ding{204} \\
 P2. Stage-2 Page Fault   & Memory               & \ding{202} \ding{208} \\
 P3. ASID Abuse           & Core                 & \ding{202} \ding{205} \\ 
 P4. TLB Flush            & Core                 & \ding{202} \ding{205} \\ 
 P5. Unprotected I/O      & Peripheral           & \ding{206} \ding{209} \\
 P6. CVM Context          & Memory               & \ding{203} \ding{207} \ding{208} \\ 
 P7. PMU Leak             & Core                 & \ding{203} \ding{207} \ding{208} \\
 P8. Cache Flush          & Core                 & \ding{202} \ding{205} \\
 P9. Firmware Interface & Memory   \& Peripheral & \ding{202} \ding{208} \ding{210}\\
 P10. Permission Table    & Memory  \& Core      & \ding{205} \ding{210} \ding{211}  \\
    \bottomrule
  \end{tabular}}
  \caption{Major attack primitives and defense mechanisms.
    \ding{202} Domain-Visor Management.
    \ding{203} Secure Trampoline for Domain Switching.
    \ding{204} CVM-aware Interrupt Controller.
    \ding{205} TLB and Cache Tagging.
    \ding{206} Device Enclave.
    \ding{207} Per-CVM PMU Context.
    \ding{208} Domain Private Memory.
    \ding{209} Encryption.
    \ding{210} Policy and Execution Separation.
    \ding{211} In-Core Isolation}
  \label{tab:security}
\end{table}

\noindent
\textbf{Case P1, P2, P3, P4, P8.} 
The hardware resources targeted by these attack primitives are fully isolated and managed by the \UMM{}.
Specifically, interrupt injection~\cite{schlüter2024heckler, WESEE}, stage-2 page table handling~\cite{hetzelt2017security, TDXRay}, ASID allocation~\cite{li2021crossline}, TLB/cache invalidation~\cite{TLB_poisoning, Zhang2023Cachewarp}, and platform information management~\cite{badaml} are all under the jurisdiction of the \UMM{}.
Resource isolation ensures the untrusted hypervisor cannot access or manipulate the resources assigned to CVM domains.
This protection is reinforced by hardware mechanisms, including the CVM-aware Interrupt Controller, TLB and cache tagging, and domain-private physical memory, which collectively prevent any circumvention of \UMM{} authority.

\noindent
\textbf{Case P6, P7.} 
Attacks exploiting CVM and PMU context leakage~\cite{li2021cipherleaks, counterseveillance} are mitigated through strict memory isolation, which grants access to context data only to the secure trampoline.
All context data is stored in the trampoline's private memory region, making it inaccessible to untrusted entities.
During a domain switch, the trampoline securely saves the current context and restores the target context, ensuring that neither a compromised CVM nor the hypervisor can tamper with the execution state.

\noindent
\textbf{Case P5.} 
I/O operations are exclusively managed by the device enclave, the only entity authorized to access the protected peripherals.
Furthermore, persistent storage data is protected by a CVM-transparent encryption layer, preventing any leakage through direct reads from the storage device.

\noindent
\textbf{Case P9, P10.}
To prevent security monitor exploitation~\cite{staleus, aspjailbreak, breakfast} and permission table manipulation~\cite{RMPocalypse2025, close_look_rmp}, \papertitle{} separates the policy layer from the execution layer (\S\ref{sec:dst}) and implements the permission table within the CPU core.
This eliminates both the runtime requests that modify the isolation state of a CVM and the possibility of tampering through caching or copying from memory.
The core-tagging mechanism also ensures that the physical address–space traces in the TLB are isolated among domains.
Additionally, to avoid special device controllers that are traditionally configured by early bootloaders (e.g., SPD in DIMMs), \papertitle{} employs the security monitor to verify the integrity of device configuration.

\subsection{TCB Analysis}
\label{sec:tcb}
The TCB of \papertitle{} comprises the \UMM{}, device enclaves, secure trampoline, and security monitor (Table~\ref{tab:code}).
The security monitor adds 815 lines of code (LoC) to OpenSBI~\cite{opensbi}, the device enclaves add 599 LoC, and the secure trampoline adds 196 LoC of assembly.
The \UMM{} is the largest component at 5,814 LoC; however, all guest-memory accesses are mediated by a verified 229-LoC Rust Guest Memory Accessor~\cite{kani-ase-2026}, while the rest of the \UMM{} runs with non-writable text and no mapped guest memory (\S\ref{sec:software_implementation}).

Overall, \papertitle{} adds 7,653 LoC of software and 1,081 LoC of Chisel to the TCB.
The secure trampoline, traversed on every domain switch, is verified with Serval~\cite{serval} to preserve per-domain memory isolation (\S\ref{sec:secure_trampoline}).
Furthermore, because the security monitor configures the \textit{Shadow Physical Memory Protection Banks} and domain switch table only at CVM creation (\S\ref{sec:memory-isolation}, \S\ref{sec:dst}), the hypervisor cannot modify them thereafter.

\begin{table}[h]
    \centering
    \renewcommand{\arraystretch}{1.1}
    \resizebox{0.47\textwidth}{!}{
    \begin{tabular}{l l r c}
      \hline
      \textbf{Type} & \textbf{Component}                             &  \textbf{LoC}    & \textbf{Language} \\
      \hline
      \multirow{5}{*}{Software} & Domain-Visor                       & 5,814            & C                 \\
                                & Guest Memory Accessor              & 229              & Rust              \\
                                & Security Monitor                   & 815              & C                 \\
                                & Device Enclaves                    & 599              & C                 \\
                                & Secure Trampoline                  & 196              & Assembly          \\
      \hline
      \multirow{3}{*}{Hardware} & Domain Resource Isolation          & 744              & Chisel            \\
                                & Domain Switch Table                & 193              & Chisel            \\
                                & CVM-aware Controller               & 144              & Chisel            \\

      \hline
    \end{tabular}} 
    \caption{The TCB introduced in \papertitle.}
    \label{tab:code}
  \end{table}

\section{Evaluation}
\label{sec:evaluation}
In this section, we evaluate our prototype of \papertitle{} and aim to answer the following seven research questions:

\noindent
\textbf{RQ1.} How much is the hardware cost? (\S\ref{sec:hardwarecosts}) \\
\textbf{RQ2.} How effective is our approach to optimizing the domain switching process? (\S\ref{sec:microbenchmarks})\\ 
\textbf{RQ3.} How does the CVM-aware interrupt controller affect interrupt latency compared to a hypervisor-managed interrupt controller? (\S\ref{sec:microbenchmarks}) \\
\textbf{RQ4.} How much scheduling overhead does \papertitle{} introduce? (\S\ref{sec:microbenchmarks}) \\
\textbf{RQ5.} How does \papertitle{} CVM perform on real-world applications? (\S\ref{sec:realworld}) \\
\textbf{RQ6.} How does \papertitle{} CVM perform under I/O-intensive workloads? (\S\ref{sec:ioperformance})\\
\textbf{RQ7.} How does \papertitle{} scale when multiple CVMs run concurrently? (\S\ref{sec:multicvm}) \\
\subsection{Experimental Setup}
\label{sec:expsetup}

We implement \papertitle{} on the Chipyard SoC framework~\cite{chipyard} with a 4-core Big-Core configuration of RocketChip~\cite{rocketchip} configured with a 128\,KB L1 I/D cache and a 1\,MB shared L2 cache, targeting the Xilinx VCU118 board~\cite{vcu118}. All cores share 512~MB of DRAM and 64\,GB of storage. We synthesize the hardware design using Vivado~\cite{vivado} and conduct cycle-accurate simulation on the Verilator~\cite{verilator} emulator configured with the emulated UART and boot ROM.

The guest OS runs Linux kernel version 5.15-rc1 bootstrapped via OpenSBI 1.3.0~\cite{opensbi}. For comparison, we use an optimized KVM with \texttt{kvmtool}~\cite{kvmtool} on Linux kernel 5.16-rc4 as the baseline, modified to avoid unnecessary scheduling during \textit{vmexit} handling. We conduct the benchmarks under two environment settings: a KVM virtual machine (4 vCPUs) and a \papertitle{} CVM (4 vCPUs). Table~\ref{tab:appbenchmarks} summarizes the benchmarks used in our evaluation.

\begin{table}[h]
  \caption{Descriptions of benchmarks.}
  \label{tab:appbenchmarks}
  \renewcommand{\arraystretch}{1}
  \resizebox{0.47\textwidth}{!}{
  \begin{tabular}{m{2.1cm}|p{6.6cm}}
    \hline
    \textbf{Name} & \textbf{Description} \\
    \hline
    cyclictest & Measures timer IRQ latency to quantify \UMM{}-mediated scheduling overhead~\cite{cyclictest}. \\
    \hline
    RV8 & RV8 workloads~\cite{rv8Bench}, used to measure normalized runtime overhead for compute-intensive applications. \\
    \hline
    CoreMark-Pro & CoreMark-Pro reports an aggregate score over its workloads~\cite{coremark} to reflect overall CPU and memory-subsystem performance. \\
    \hline
    Redis & redis-benchmark~\cite{redisbench} with 32 clients and 10{,}000 requests over 7 operations: ping, set, get, incr, lpush, lpop, and hset. \\
    \hline
    Memcached & Memcached running mc-benchmark~\cite{memcachedbench} with Set/Get under 25, 50, and 100 clients. \\
    \hline
    IOZone & Standard iozone-benchmark~\cite{iozonebench} with file sizes from 512\,KB to 8\,MB and record lengths from 64\,KB to 256\,KB. \\
    \hline
  \end{tabular}}
  \vspace{-10px}
\end{table}

\subsection{Hardware Costs}
\label{sec:hardwarecosts}
\begin{figure}[h]
  \centering
  \includegraphics[width=0.235\textwidth]{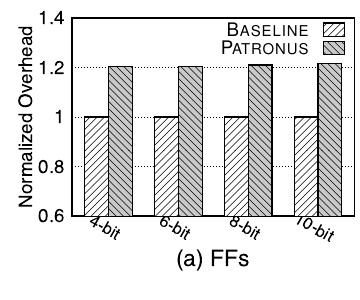}
  \vspace{-10px}
  \includegraphics[width=0.235\textwidth]{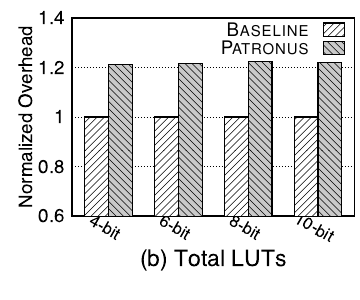}
  \vspace{-10px}
  \caption{Normalized hardware costs of \papertitle{}.}
  \label{fig:hw_costs}
\end{figure}

Hardware overhead is evaluated by measuring resource utilization in Vivado~\cite{vivado}.
We synthesize the design with different \texttt{CVMID} widths (4, 6, 8, and 10 bits) and compare them against the unmodified RocketChip baseline to assess scalability. As shown in Figure~\ref{fig:hw_costs}, the 4-bit \texttt{CVMID} configuration incurs moderate overhead, increasing FF usage by 20.31\% and LUT usage by 21.32\%. Scaling to 10 bits, which supports up to 1,024 CVMs, increases FFs by 21.51\% and LUTs by 22\% relative to baseline.

\subsection{Microbenchmarks}
\label{sec:microbenchmarks}

We evaluate the runtime overhead of the hardware extensions introduced by \papertitle{}, focusing on two key components: the domain switch table and the CVM-aware interrupt controller.
Each component is measured independently using customized bare-metal applications.

\begin{figure}[t]
  \subfigure{\label{fig:microbenchmarks-a}\includegraphics[width=0.23\textwidth]{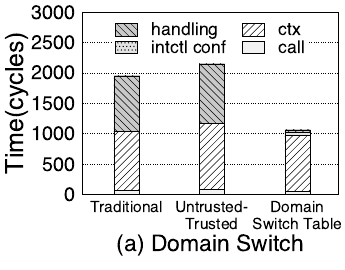}}
  \vspace{-5px}
  \subfigure{\label{fig:microbenchmarks-b}\includegraphics[width=0.23\textwidth]{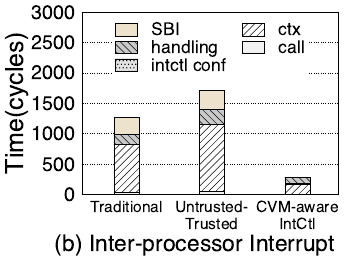}}
  \vspace{-5px}
  \caption{\textbf{Micro-operation breakdown.}
  (a)~Domain-switch latency. (b)~IPI latency.
  \underline{call} denotes a confidential call (\texttt{CCALL}/\texttt{VMRUN}) or a standard \texttt{ecall}.
  \underline{ctx} means save the previous context and restore the new one.
  \underline{intctl conf} denotes interrupt controller configuration.
  \underline{handling} denotes context-switch security checks, and physical memory reconfiguration and concrete request handling.
  \underline{intctl mmio} denotes MMIO access for configuring the CVM-aware interrupt controller.
  \underline{SBI} denotes the \texttt{supervisor binary interface} used to request the monitor.}
  \label{fig:microbenchmarks}
\end{figure} 
For \textbf{RQ2}, we evaluate the latency of switching from the hypervisor to a CVM using three methods (Figure~\ref{fig:microbenchmarks-a}). 
\textit{Traditional} requires the untrusted hypervisor to trap into the security monitor before entering the CVM, and \textit{Untrusted-Trusted} additionally passes through the trusted hypervisor.
In contrast, the \textit{Domain Switch Table} method leverages hardware instructions (\texttt{CCALL} and \texttt{VMRUN}) to perform a direct switch via the secure trampoline. 
As shown in Figure~\ref{fig:microbenchmarks-a}, the \textit{Domain Switch Table} reduces the switching cost to 1,061 cycles, compared to 1,947 cycles for \textit{Traditional}, achieving a 45\% reduction in latency.

For \textbf{RQ3}, we measure CVM inter-processor interrupt (IPI) latency using a hypervisor-managed interrupt controller and a CVM-aware interrupt controller, respectively (Figure~\ref{fig:microbenchmarks-b}). 
With the hypervisor-managed controller, an IPI to a CVM must first exit to the hypervisor, resulting in a latency of 1,264 cycles for \textit{Traditional} and 1,713 cycles for \textit{Untrusted-Trusted}. 
In contrast, the CVM-aware controller delivers the IPI directly to the target CVM in just 280 cycles, eliminating hypervisor involvement and reducing latency by approximately 4.5$\times$.

\begin{figure}[h]
  \centering
  \includegraphics[width=0.34\textwidth]{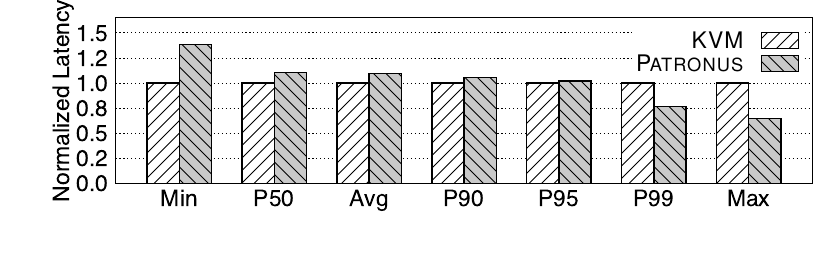}
  \vspace{-10px}
  \caption{Scheduling overhead of \papertitle{}}
  \label{fig:cyclictest_latency}
\end{figure}

\noindent
\textbf{Scheduling Overhead.}
We evaluate scheduling overhead using \texttt{cyclictest}~\cite{cyclictest}, which measures the latency between a timer expiration and the resumption of the waiting thread.
Because \papertitle{} routes timer interrupts through the \UMM{} before yielding to the hypervisor, the scheduling path incurs an extra switch compared to the KVM.

As shown in Figure~\ref{fig:cyclictest_latency}, \papertitle{} incurs a roughly 10\% overhead over KVM at the median (P50) and average, reflecting the fixed cost of the extra domain switch on every timer interrupt.
At the tail (P99), however, \papertitle{} reduces latency by 23\% relative to KVM. Under extreme conditions, KVM's multi-stage scheduling path produces occasional latency spikes, whereas \papertitle{} follows a simple, fixed interrupt path.

\subsection{Real-world Applications}
\label{sec:realworld}
To address \textbf{RQ5}, we evaluate real-world compute-intensive and memory-intensive applications.

\begin{figure}
  \subfigure{\label{fig:rv8}\includegraphics[width=0.225\textwidth]{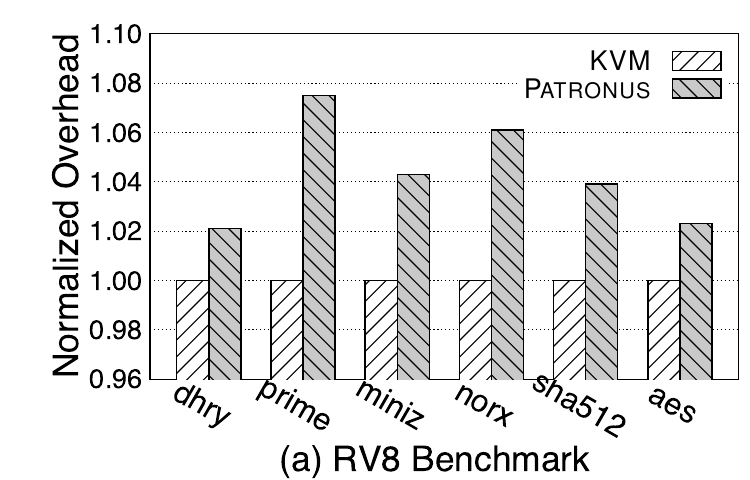}}
  \vspace{-1em}
  \subfigure{\label{fig:coremark}\includegraphics[width=0.225\textwidth]{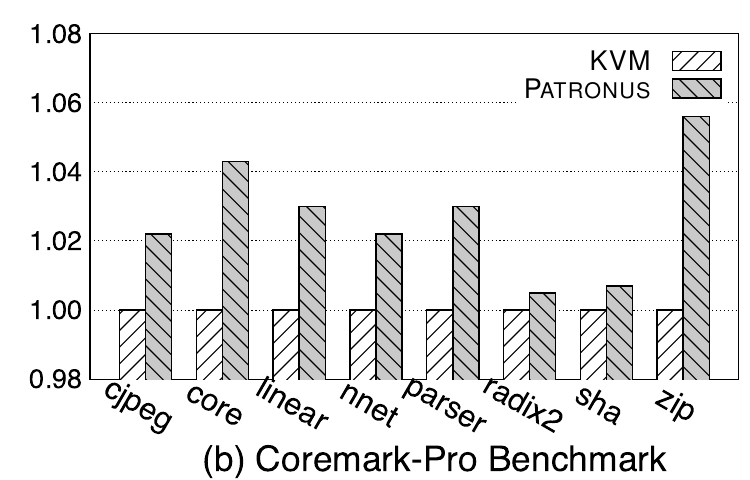}}\\
  \vspace{-1em}%
  \subfigure{\label{fig:redis}\includegraphics[width=0.225\textwidth]{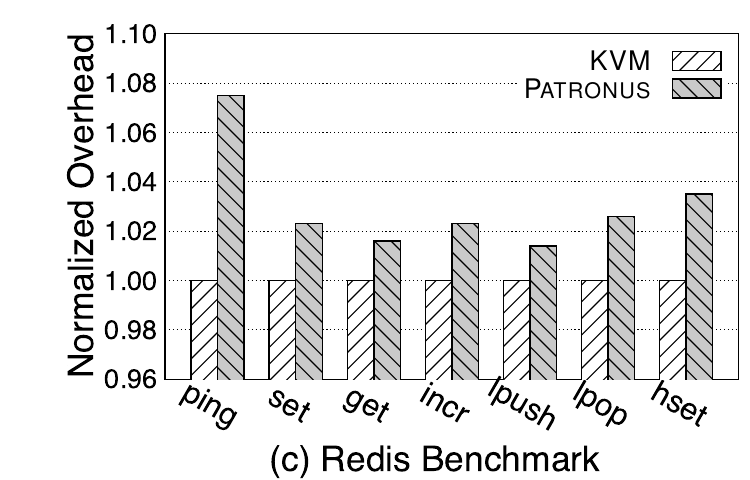}}
  \subfigure{\label{fig:memcached}\includegraphics[width=0.225\textwidth]{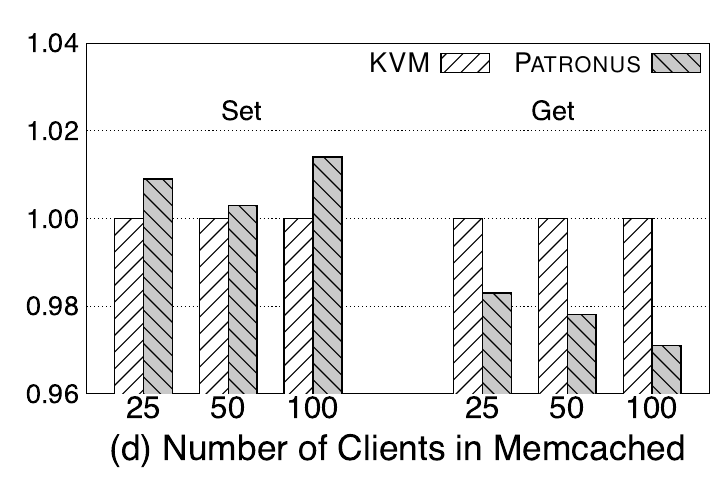}}
  \caption{Normalized overhead of real-world applications.}
  \vspace{-8px}
  \label{fig:realworld}
\end{figure}

\noindent
\textbf{Compute-intensive}. Figure~\ref{fig:rv8} and Figure~\ref{fig:coremark} present the normalized performance overhead of \papertitle{} relative to KVM using the RV8~\cite{rv8Bench} and Coremark-Pro~\cite{coremark} benchmarks. 
Across the RV8 workloads, \papertitle{} incurs 2.1\% to 7.5\% overhead compared to KVM, 4.4\% on average. 
In Coremark-Pro, the overhead ranges from 0.5\% to 5.6\%, 2.7\% on average. 

\noindent
\textbf{Memory-intensive}.
Figure~\ref{fig:redis} shows the normalized overhead of \papertitle{} relative to KVM when running Redis.
Across most operations, the performance difference is negligible, with \papertitle{} incurring below 7.5\% overhead.
This efficiency stems from the fact that frequent inter-processor interrupts (IPIs) between cores trigger multiple \textit{vmexit} events from the guest kernel to the \UMM{}, which \papertitle{} handles without involving the untrusted hypervisor as we evaluated in \S\ref{sec:microbenchmarks}.
Figure~\ref{fig:memcached} presents the performance of \papertitle{} running Memcached under varying client loads.
For both \textit{Set} and \textit{Get} operations, overhead increases slightly as the number of clients grows but remains modest, within 3\% relative to KVM.

\subsection{I/O Performance Evaluation}
\label{sec:ioperformance}

For \textbf{RQ6}, we maintain the same hardware configuration as in \textbf{RQ5} and use IOZone~\cite{iozonebench} to evaluate the performance of the device enclave under file I/O workloads.
Our system supports block I/O requests: when the \texttt{virtio backend} driver in \UMM{} receives a request, it issues the \texttt{CCALL} instruction to enter the device enclave, where the device driver interacts directly with the peripheral to complete the request.
The main contributors to I/O overhead are memory copying, device operations, and domain switching.

\begin{figure}[t]
  \includegraphics[width=0.225\textwidth]{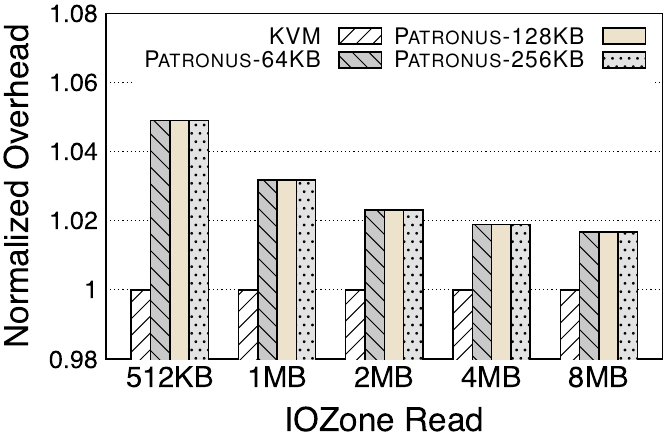}
  \includegraphics[width=0.225\textwidth]{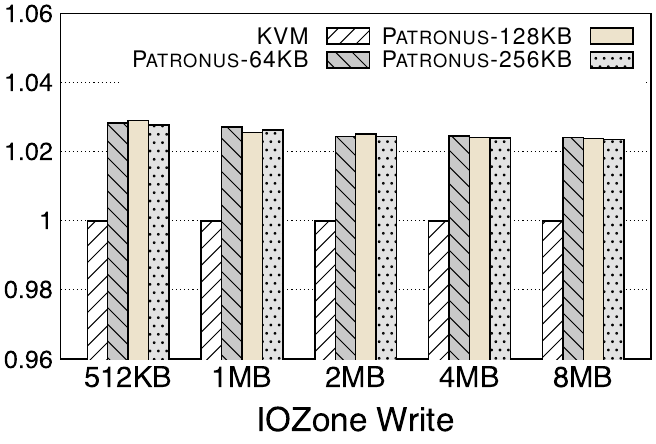}
  \caption{Normalized overhead of IOZone benchmark.}
  \label{fig:iozone}
  \vspace{-10px}
\end{figure}

We measure sequential read and write performance using IOZone with data sizes ranging from 512\,KB to 8\,MB and record lengths ranging from 64\,KB to 256\,KB (Figure~\ref{fig:iozone}).
Variations in record length do not significantly affect I/O request patterns, as the page cache merges multiple blocks into a single, larger request, resulting in similar performance across record lengths.
With the hardware-assisted domain-switch optimization, \papertitle{} sustains an overall I/O performance overhead below 4.9\%.

\subsection{Multi-CVM Scalability}
\label{sec:multicvm}

\begin{figure}[t]
  \vspace{-10px}
  \subfigure{\label{fig:multicvm-a}\includegraphics[width=0.215\textwidth]{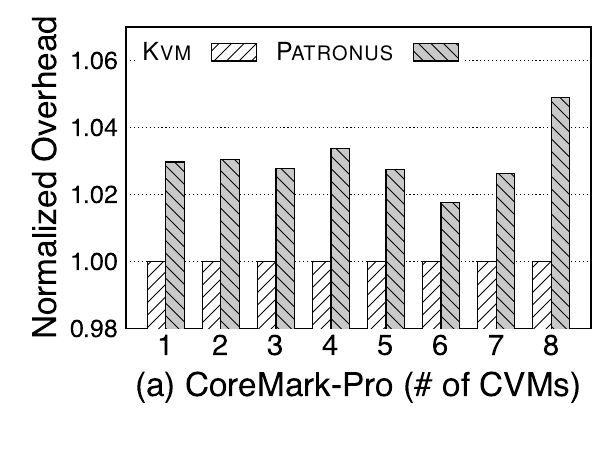}}
  \vspace{-8px}
  \subfigure{\label{fig:multicvm-b}\includegraphics[width=0.245\textwidth]{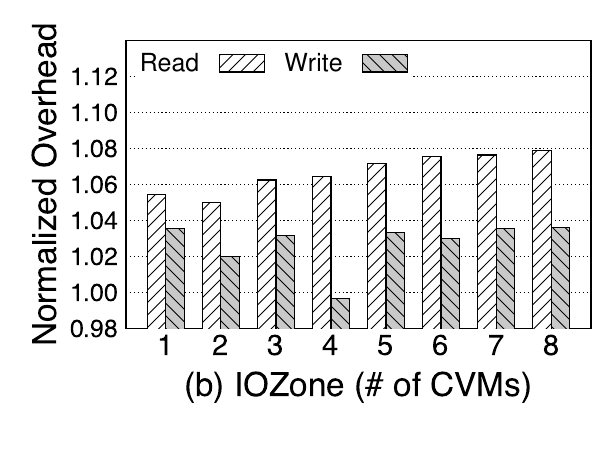}}
  \vspace{-8px}
  \caption{Multi-CVM performance.}
  \label{fig:multicvm}
  \vspace{-10px}
\end{figure}
To address \textbf{RQ7}, we run $N$ concurrent CVMs ($N = 1$ to $8$) on \papertitle{} and on KVM.
For CoreMark-Pro (Figure~\ref{fig:multicvm-a}), \papertitle{}'s overhead stays between 1.8\% and 3.4\% for up to seven CVMs and rises to 4.9\% with eight CVMs.
For IOZone (Figure~\ref{fig:multicvm-b}), \papertitle{}'s write overhead stays within 3.6\% for all $N$, while read overhead grows from 5.5\% with one CVM to 7.9\% with eight CVMs, confirming the scalability of the device-enclave I/O path.

\section{Related Works}

\noindent
\textbf{Recent Developments in CVMs.}
Recent research has advanced the security and functionality of CVMs.
00SEVen \cite{00SEVen} and TETD \cite{tetd} introduce a secure mechanism for inspecting CVMs without compromising confidentiality for SEV and TDX, respectively.
VeriSmo \cite{verismo} develops a formally verified security module for CVMs, offering code integrity, runtime measurement, guarantees of functional correctness and secure information flow.
TDXplorer~\cite{tdxplorer} analyzes the Intel TDX module by running its binary in an emulation environment retrofitted from a regular VM and exploring its execution symbolically.
Gramine-TDX \cite{Gramine-TDX} minimizes the TCB by providing a lightweight library OS for running slim, unmodified Linux workloads in a CVM. 
INCOGNITOS \cite{INCOGNITOS} designs a unikernel architecture to obfuscate the entire CVM software stack, defending against software-based side-channel attacks. 
PATRONUS is orthogonal to these approaches, emphasizing hardware-assisted per-CVM resource management with strong isolation from the untrusted hypervisor.

\noindent
\textbf{TEEs on RISC-V.}
Sanctum~\cite{costan2016sanctum}, Keystone~\cite{lee2020keystone}, TIMBER-V~\cite{timber-v}, Penglai~\cite{feng2021scalable}, Elasticlave~\cite{elasticlave}, and CURE~\cite{bahmani2021cure} provide user-level enclaves on RISC-V, leaving runtime resource management to the untrusted OS.
CoVE~\cite{cove}, Zion~\cite{zion}, and HyperTEE~\cite{hypertee} extend protection to entire VMs.
Cerberus~\cite{cerberus} and Dorami~\cite{dorami} harden the monitor itself, via formally verified memory sharing and privilege separation from monitor-mode firmware, respectively.
In contrast, \papertitle{} moves resource management into per-CVM \UMM{}s and performs domain switches in hardware via the Domain Switch Table.

\section{Conclusion}

We presented \papertitle{}, a RISC-V CVM framework that eliminates hypervisor-level attack primitives by revoking the hypervisor's control over resources. 
Each CVM manages its own memory, cores, and interrupts via the \UMM{} within a securely isolated domain. 
We introduce the Domain Switch Table and a CVM-aware interrupt controller to enable secure domain management and secure interrupt delivery. 
Our prototype demonstrates that \papertitle{} mitigates all 10 known primitives while incurring only 8\% performance overhead.

\section*{Acknowledgments}
We are grateful to COMPASS members for discussions and support.
This work is partly supported by the National Natural Science Foundation of China under Grant No.~U24A6009.

\bibliographystyle{IEEEtran}
\bibliography{./references}

@misc{amdsp,
  year = 2022, 
  title = {AMD Secure Processor for Confidential Computing Security Review},
  note = {\url{https://storage.googleapis.com/gweb-uniblog-publish-prod/documents/AMD_GPZ-Technical_Report_FINAL_05_2022.pdf}},
  lastaccessed = "June 7, 2024",  
}

@article{costan2016intel,
  title={Intel SGX explained},
  author={Costan, Victor and Devadas, Srinivas},
  journal={Cryptology ePrint Archive},
  year={2016}
}

@inproceedings{brasser2019sanctuary,
  title={SANCTUARY: ARMing TrustZone with User-space Enclaves.},
  author={Brasser, Ferdinand and Gens, David and Jauernig, Patrick and Sadeghi, Ahmad-Reza and Stapf, Emmanuel},
  booktitle={NDSS},
  year={2019}
}

@INPROCEEDINGS{sanctum_bootloader,
  author={Lebedev, Ilia and Hogan, Kyle and Devadas, Srinivas},
  booktitle={2018 IEEE 31st Computer Security Foundations Symposium (CSF)}, 
  title={Invited Paper: Secure Boot and Remote Attestation in the Sanctum Processor}, 
  year={2018},
  volume={},
  number={},
  pages={46-60},
  doi={10.1109/CSF.2018.00011}}

@inproceedings{costan2016sanctum,
  title={Sanctum: Minimal hardware extensions for strong software isolation},
  author={Costan, Victor and Lebedev, Ilia and Devadas, Srinivas},
  booktitle={25th USENIX Security Symposium (USENIX Security 16)},
  pages={857--874},
  year={2016}
}

@inproceedings{lee2020keystone,
  title={Keystone: An open framework for architecting trusted execution environments},
  author={Lee, Dayeol and Kohlbrenner, David and Shinde, Shweta and Asanovi{\'c}, Krste and Song, Dawn},
  booktitle={Proceedings of the Fifteenth European Conference on Computer Systems},
  pages={1--16},
  year={2020}
}

@inproceedings{feng2021scalable,
  title={Scalable Memory Protection in the PENGLAI Enclave},
  author={Feng, Erhu and Lu, Xu and Du, Dong and Yang, Bicheng and Jiang, Xueqiang and Xia, Yubin and Zang, Binyu and Chen, Haibo},
  booktitle={15th USENIX Symposium on Operating Systems Design and Implementation OSDI 21},
  pages={275--294},
  year={2021}
}

@inproceedings{timber-v,
  title={Timber-v: Tag-isolated memory bringing fine-grained enclaves to risc-v.},
  author={Weiser, Samuel and Werner, Mario and Brasser, Ferdinand and Malenko, Maja and Mangard, Stefan and Sadeghi, Ahmad-Reza},
  booktitle={NDSS},
  year={2019}
}

@inproceedings{bahmani2021cure,
  title={{CURE}: A security architecture with {CUstomizable} and resilient enclaves},
  author={Bahmani, Raad and Brasser, Ferdinand and Dessouky, Ghada and Jauernig, Patrick and Klimmek, Matthias and Sadeghi, Ahmad-Reza and Stapf, Emmanuel},
  booktitle={30th USENIX Security Symposium (USENIX Security 21)},
  pages={1073--1090},
  year={2021}
}

@misc{amdsev,
  year = 2024,
  title="SEV-SNP strengthening vm isolation with integrity protection and more",
  note = {\url{https://www.amd.com/content/dam/amd/en/documents/epyc-business-docs/white-papers/SEV-SNP-strengthening-vm-isolation-with-integrity-protection-and-more.pdf}},
  lastaccessed = "June 7, 2023",
}

@conference{SEV2016,
  author = {David Kaplan},
  title = {{AMD} x86 Memory Encryption Technologies},
  booktitle = {USENIX Workshop on Hot Topics in Cloud Computing (HotCloud)},
  year = {2016},
  address = {Austin, TX},
  publisher = {USENIX Association},
  month = aug
}

@misc{tdx,
  year = 2024,
  title = {Intel Trust Domain Extension},
  note = {\url{https://cdrdv2-public.intel.com/690419/TDX-Whitepaper-February2022.pdf}},
  lastaccessed = "April 8, 2025"
}

@misc{sev-es,
  title={EXTENDING SECURE ENCRYPTED VIRTUALIZATION WITH SEV-ES},
  note={\url{https://events19.linuxfoundation.org/wp-content/uploads/2017/12/Extending-Secure-Encrypted-Virtualization-with-SEV-ES-Thomas-Lendacky-AMD.pdf}},
  year={2024}
}

@article{cheng2023intel,
  title={Intel TDX Demystified: A Top-Down Approach},
  author={Cheng, Pau-Chen and Ozga, Wojciech and Valdez, Enriquillo and Ahmed, Salman and Gu, Zhongshu and Jamjoom, Hani and Franke, Hubertus and Bottomley, James},
  journal={arXiv preprint arXiv:2303.15540},
  year={2023}
}

@misc{armccawhitepaper,
  year = 2024,
  title={arm confidential computing architecture},
  note={\url{https://www.arm.com/architecture/security-features/arm-confidential-compute-architecture}},
  lastaccessed = "June 7, 2023",
}

@inproceedings {verificationCCA,
author = {Xupeng Li and Xuheng Li and Christoffer Dall and Ronghui Gu and Jason Nieh and Yousuf Sait and Gareth Stockwell},
title = {Design and Verification of the Arm Confidential Compute Architecture},
booktitle = {16th USENIX Symposium on Operating Systems Design and Implementation (OSDI 22)},
year = {2022},
isbn = {978-1-939133-28-1},
address = {Carlsbad, CA},
pages = {465--484},
url = {https://www.usenix.org/conference/osdi22/presentation/li},
publisher = {USENIX Association},
month = jul
}

@inproceedings{jia2022hyperenclave,
  title={{HyperEnclave}: An Open and Cross-platform Trusted Execution Environment},
  author={Jia, Yuekai and Liu, Shuang and Wang, Wenhao and Chen, Yu and Zhai, Zhengde and Yan, Shoumeng and He, Zhengyu},
  booktitle={2022 USENIX Annual Technical Conference (USENIX ATC 22)},
  pages={437--454},
  year={2022}
}

@inproceedings{zhang2011cloudvisor,
  title={Cloudvisor: retrofitting protection of virtual machines in multi-tenant cloud with nested virtualization},
  author={Zhang, Fengzhe and Chen, Jin and Chen, Haibo and Zang, Binyu},
  booktitle={Proceedings of the twenty-third acm symposium on operating systems principles},
  pages={203--216},
  year={2011}
}

@inproceedings{xia2013architecture,
  title={Architecture support for guest-transparent vm protection from untrusted hypervisor and physical attacks},
  author={Xia, Yubin and Liu, Yutao and Chen, Haibo},
  booktitle={2013 IEEE 19th International Symposium on High Performance Computer Architecture (HPCA)},
  pages={246--257},
  year={2013},
  organization={IEEE}
}

@inproceedings{li2019protecting,
  title={Protecting cloud virtual machines from hypervisor and host operating system exploits},
  author={Li, Shih-Wei and Koh, John S and Nieh, Jason},
  booktitle={28th USENIX Security Symposium (USENIX Security 19)},
  pages={1357--1374},
  year={2019}
}

@inproceedings {00SEVen,
author = {Fabian Schwarz and Christian Rossow},
title = {{00SEVen} {\textendash} Re-enabling Virtual Machine Forensics: Introspecting Confidential {VMs} Using Privileged {in-VM} Agents},
booktitle = {33rd USENIX Security Symposium (USENIX Security 24)},
year = {2024},
isbn = {978-1-939133-44-1},
address = {Philadelphia, PA},
pages = {1651--1668},
url = {https://www.usenix.org/conference/usenixsecurity24/presentation/schwarz},
publisher = {USENIX Association},
month = aug
}

@inproceedings {verismo,
author = {Ziqiao Zhou and Anjali and Weiteng Chen and Sishuai Gong and Chris Hawblitzel and Weidong Cui},
title = {{VeriSMo}: A Verified Security Module for Confidential {VMs}},
booktitle = {18th USENIX Symposium on Operating Systems Design and Implementation (OSDI 24)},
year = {2024},
isbn = {978-1-939133-40-3},
address = {Santa Clara, CA},
pages = {599--614},
url = {https://www.usenix.org/conference/osdi24/presentation/zhou},
publisher = {USENIX Association},
month = jul
}

@inproceedings{Gramine-TDX,
  title = {Gramine-TDX: A Lightweight OS Kernel for Confidential VMs},
  author = {Dmitrii Kuvaiskii and Dimitrios Stavrakakis and Kailun Qin and Cedric Xing and Pramod Bhatotia and Mona Vij},
  booktitle = {Proceedings of the 2024 ACM SIGSAC Conference on Computer and Communications Security (CCS)},
  year = {2024}
}

@inproceedings{shen2020occlum,
  title={Occlum: Secure and efficient multitasking inside a single enclave of intel sgx},
  author={Shen, Youren and Tian, Hongliang and Chen, Yu and Chen, Kang and Wang, Runji and Xu, Yi and Xia, Yubin and Yan, Shoumeng},
  booktitle={Proceedings of the Twenty-Fifth International Conference on Architectural Support for Programming Languages and Operating Systems},
  pages={955--970},
  year={2020}
}

@inproceedings {li2021cipherleaks,
author = {Li, Mengyuan and Zhang, Yinqian and Wang, Huibo and Li, Kang and Cheng, Yueqiang},
title = {CIPHERLEAKS: Breaking Constant-time Cryptography on AMD SEV via the Ciphertext Side Channel},
booktitle = {30th USENIX Security Symposium (USENIX Security 21)},
year = {2021},
isbn = {978-1-939133-24-3},
pages = {717--732},
url = {https://www.usenix.org/conference/usenixsecurity21/presentation/li-mengyuan},
publisher = {USENIX Association},
month = aug,
}

@inproceedings{counterseveillance,
  title={CounterSEVeillance: Performance-Counter Attacks on AMD SEV-SNP},
  author={Gast, Stefan and Weissteiner, Hannes and Schr{\"o}der, Robin Leander and Gruss, Daniel},
  booktitle={Network and Distributed System Security Symposium 2025: NDSS 2025},
  year={2025}
}

@inproceedings{li2021crossline,
  title={Crossline: Breaking" security-by-crash" based memory isolation in amd sev},
  author={Li, Mengyuan and Zhang, Yinqian and Lin, Zhiqiang},
  booktitle={Proceedings of the 2021 ACM SIGSAC Conference on Computer and Communications Security},
  pages={2937--2950},
  year={2021}
}

@inproceedings{TLB_poisoning, 
  author = {Li, Mengyuan and Zhang, Yinqian and Wang, Huibo and Li, Kang and Cheng, Yueqiang}, 
  title = {TLB Poisoning Attacks on AMD Secure Encrypted Virtualization}, 
  year = {2021}, 
  isbn = {9781450385794}, 
  publisher = {Association for Computing Machinery}, 
  address = {New York, NY, USA}, 
  url = {https://doi.org/10.1145/3485832.3485876}, 
  doi = {10.1145/3485832.3485876}, 
  booktitle = {Proceedings of the 37th Annual Computer Security Applications Conference}, 
  pages = {609–619}, 
  numpages = {11}, 
  location = {, Virtual Event, USA, }, 
  series = {ACSAC '21} 
}

@inproceedings{close_look_rmp,
  author = {Bagia, Alexis and Ulitzsch, Vincent Quentin and Trujillo, Dani\"{e}l and Li, Mengyuan and Yan, Mengjia and Seifert, Jean-Pierre},
  title = {A Close Look at RMP Entry Caching and Its Security Implications in SEV-SNP},
  year = {2025},
  isbn = {9798400721984},
  publisher = {Association for Computing Machinery},
  address = {New York, NY, USA},
  url = {https://doi.org/10.1145/3768725.3768727},
  doi = {10.1145/3768725.3768727},
  booktitle = {Proceedings of the 14th International Workshop on Hardware and Architectural Support for Security and Privacy},
  pages = {10–18},
  numpages = {9},
  location = {},
  series = {HASP '25}
}

@inproceedings{RMPocalypse2025,
  title     = {RMPocalypse: How a Catch-22 Breaks AMD SEV-SNP},
  author    = {Schlüter, Benedict and Shinde, Shweta},
  year      = {2025},
  booktitle = {Proceedings of the 2025 on ACM SIGSAC Conference on Computer and Communications Security},
  publisher = {Association for Computing Machinery},
  series    = {CCS '25},
}

@inproceedings{badram,
  title     = {{BadRAM}: Practical Memory Aliasing Attacks on Trusted Execution Environments},
  author    = {De Meulemeester, Jesse and Wilke, Luca and Oswald, David and Eisenbarth, Thomas and Verbauwhede, Ingrid and Van Bulck, Jo},
  booktitle = {46th {IEEE} Symposium on Security and Privacy ({S\&P})},
  month     = May,
  year      = 2025,
}

@inproceedings{wiretap,
    title     = {WireTap: Breaking Server SGX via DRAM Bus Interposition},
    booktitle = {2025 SIGSAC Conference on Computer and Communications Security (CCS '25)},
    author    = {Alex Seto and Oytun Kuday Duran and Samy Amer and Jalen Chuang and Stephan van Schaik and Daniel Genkin and Christina Garman},
    url       = {https://wiretap.fail},
    publisher = {Association for Computing Machinery},
    year      = {2025},
}

@inproceedings{tee-fail,
    title     = {TEE.fail: Breaking Trusted Execution Environments via DDR5 Memory Bus Interposition},
    booktitle = {47th IEEE Symposium on Security and Privacy (IEEE S\&P '26)},
    author    = {Jalen Chuang and Alex Seto and Nicolas Berrios and Stephan van Schaik and Christina Garman and Daniel Genkin},
    url       = {https://tee.fail},
    publisher = {IEEE Computer Society},
    year      = {2026},
}

@inproceedings{ddrop,
    title     = {{DDRop}: Active Memory Interposer Attacks on Confidential {VMs} by Dropping {DDR5} Writes},
    booktitle = {2026 SIGSAC Conference on Computer and Communications Security (CCS '26)},
    author    = {De Meulemeester, Jesse and Gloor, Stefan and Jattke, Patrick and Moghimi, Daniel and Oswald, David and Thompson, Martin and Razavi, Kaveh and Verbauwhede, Ingrid and Van Bulck, Jo},
    doi       = {10.1145/3830454.3846578},
    publisher = {Association for Computing Machinery},
    year      = {2026},
}

@inproceedings{tdxplorer,
    title     = {A System Framework to Symbolically Explore {Intel} {TDX} Module Execution},
    booktitle = {2025 SIGSAC Conference on Computer and Communications Security (CCS '25)},
    author    = {Pitigalaarachchi, Pansilu and Ding, Xuhua},
    doi       = {10.1145/3719027.3765212},
    publisher = {Association for Computing Machinery},
    year      = {2025},
}

@inproceedings{aexnstep,
    title     = {{AEX-NStep}: Probabilistic Interrupt Counting Attacks on {Intel} {SGX}},
    booktitle = {47th IEEE Symposium on Security and Privacy (IEEE S\&P '26)},
    author    = {Dutly, Nicolas and Groschupp, Friederike and Puddu, Ivan and Kostiainen, Kari and {\v{C}}apkun, Srdjan},
    publisher = {IEEE Computer Society},
    year      = {2026},
}

@inproceedings{mstep,
  author       = {Rodrigues, Cristiano and Bognar, Marton and Pinto, Sandro and Van Bulck, Jo},
  title        = {{M-Step}: A Single-Stepping Framework for Side-Channel Analysis on {TrustZone-M}},
  booktitle    = {Proceedings of the 35th USENIX Security Symposium},
  series       = {USENIX Security '26},
  year         = {2026},
  month        = aug,
  address      = {Baltimore, MD, USA},
  publisher    = {USENIX Association}
}

@inproceedings{scase,
  author       = {Weber, Daniel and Gerlach, Lukas and Trampert, Leon and L{\"u}, Youheng and Van Bulck, Jo and Schwarz, Michael},
  title        = {{SCASE}: Automated Secret Recovery via Side-Channel-Assisted Symbolic Execution},
  booktitle    = {Proceedings of the 34th USENIX Security Symposium},
  series       = {USENIX Security '25},
  year         = {2025},
  month        = aug,
  address      = {Seattle, WA, USA},
  publisher    = {USENIX Association}
}

@inproceedings{foundintranslation,
  author       = {Jia, Grace and Wong, Alex and Khandelwal, Anurag},
  title        = {Found in Translation: A Generative Language Modeling Approach to Memory Access Pattern Attacks},
  booktitle    = {Proceedings of the 34th USENIX Security Symposium},
  series       = {USENIX Security '25},
  year         = {2025},
  month        = aug,
  address      = {Seattle, WA, USA},
  publisher    = {USENIX Association}
}

@inproceedings{ciphersteal,
    title     = {{CipherSteal}: Stealing Input Data from {TEE}-Shielded Neural Networks with Ciphertext Side Channels},
    booktitle = {46th IEEE Symposium on Security and Privacy (IEEE S\&P '25)},
    author    = {Yuan, Yuanyuan and Liu, Zhibo and Deng, Sen and Chen, Yanzuo and Wang, Shuai and Zhang, Yinqian and Su, Zhendong},
    publisher = {IEEE Computer Society},
    year      = {2025},
}

@inproceedings{shadows,
  author       = {Peng, Wei and Li, Yinshuai and Zhang, Yinqian},
  title        = {Shadows in Cipher Spaces: Exploiting Tweak Repetition in Hardware Memory Encryption},
  booktitle    = {Proceedings of the 34th USENIX Security Symposium},
  series       = {USENIX Security '25},
  year         = {2025},
  month        = aug,
  address      = {Seattle, WA, USA},
  publisher    = {USENIX Association}
}

@inproceedings{heracles,
    title     = {Heracles: Chosen Plaintext Attack on {AMD} {SEV-SNP}},
    booktitle = {2025 SIGSAC Conference on Computer and Communications Security (CCS '25)},
    author    = {Schl{\"u}ter, Benedict and Wech, Christoph and Shinde, Shweta},
    publisher = {Association for Computing Machinery},
    year      = {2025},
}

@inproceedings{breakfast,
    title     = {{BreakFAST}: Confused Deputy Attack on Infinity Fabric to Break {AMD} {SEV-SNP}},
    booktitle = {47th IEEE Symposium on Security and Privacy (IEEE S\&P '26)},
    author    = {Giersfeld, Philipp and Schl{\"u}ter, Benedict and Shinde, Shweta},
    publisher = {IEEE Computer Society},
    year      = {2026},
}

@inproceedings{leafblower,
    title     = {{Leafblower}: a Leakage Attack Against {TEE}-Based Encrypted Databases},
    booktitle = {47th IEEE Symposium on Security and Privacy (IEEE S\&P '26)},
    author    = {Espiritu, Zachary and Kamara, Seny and Moataz, Tarik and Ogier, Valentin},
    publisher = {IEEE Computer Society},
    year      = {2026},
}

@inproceedings{skyfall,
    title     = {{Skyfall}: Microarchitectural Data Sampling on {AMD}},
    booktitle = {48th IEEE Symposium on Security and Privacy (IEEE S\&P '27)},
    author    = {Schl{\"u}ter, Benedict and Vezz{\`u}, Alessandro and Moghimi, Daniel and Shinde, Shweta},
    publisher = {IEEE Computer Society},
    year      = {2027},
}

@inproceedings{aspjailbreak,
  author       = {Shen, Muyan and Ma, Hongzhan and Shang, Ketong and Qu, Ruofei and Qin, Yu and Feng, Dengguo},
  title        = {Jailbreaking the {AMD} Secure Processor: Enabling Live Analysis of {SEV-SNP}'s Undocumented Security Boundaries},
  booktitle    = {Proceedings of the 35th USENIX Security Symposium},
  series       = {USENIX Security '26},
  year         = {2026},
  month        = aug,
  address      = {Baltimore, MD, USA},
  publisher    = {USENIX Association}
}

@inproceedings{staleus,
  author       = {Schl{\"u}ter, Benedict and Shinde, Shweta},
  title        = {{STALEUS}: Breaking {AMD} {SEV-SNP} via Memory Incoherence},
  booktitle    = {Proceedings of the 35th USENIX Security Symposium},
  series       = {USENIX Security '26},
  year         = {2026},
  month        = aug,
  address      = {Baltimore, MD, USA},
  publisher    = {USENIX Association}
}

@inproceedings{fabricked,
  author       = {Schl{\"u}ter, Benedict and Wech, Christoph and Shinde, Shweta},
  title        = {{FABRICKED}: Misconfiguring Infinity Fabric to Break {AMD} {SEV-SNP}},
  booktitle    = {Proceedings of the 35th USENIX Security Symposium},
  series       = {USENIX Security '26},
  year         = {2026},
  month        = aug,
  address      = {Baltimore, MD, USA},
  publisher    = {USENIX Association}
}

@inproceedings{elasticlave,
  author       = {Yu, Jason Zhijingcheng and Shinde, Shweta and Carlson, Trevor E. and Saxena, Prateek},
  title        = {Elasticlave: An Efficient Memory Model for Enclaves},
  booktitle    = {Proceedings of the 31st USENIX Security Symposium},
  series       = {USENIX Security '22},
  year         = {2022},
  month        = aug,
  address      = {Boston, MA, USA},
  pages        = {4111--4128},
  publisher    = {USENIX Association}
}

@inproceedings{mior,
    title     = {{Mior}: Breaking {AMD} {SEV-SNP} with Device-as-Memory},
    booktitle = {2026 SIGSAC Conference on Computer and Communications Security (CCS '26)},
    author    = {Wech, Chris and Giersfeld, Philipp and Schl{\"u}ter, Benedict and Shinde, Shweta},
    doi       = {10.1145/3830454.3846723},
    publisher = {Association for Computing Machinery},
    year      = {2026},
}

@misc{power_management,
  title={KVM: Arm SMMUv3 driver for pKVM},
  author = {Jonathan Corbet},
  year = {2022},
  url={https://lwn.net/Articles/921869/}
}

@inproceedings{badaml,
  author = {Satoru, Takekoshi and Manami, Mori and Takaaki, Fukai and Takahiro, Shinagawa},
  booktitle = {Proceedings of the 2025 ACM SIGSAC Conference on Computer and Communications Security},
  title = {BadAML: exploiting legacy firmware interfaces to compromise confidential virtual machines},
  year = {2025},
}

@misc{WESEE,
      title={WeSee: Using Malicious \#VC Interrupts to Break AMD SEV-SNP}, 
      author={Benedict Schlüter and Supraja Sridhara and Andrin Bertschi and Shweta Shinde},
      year={2024},
      eprint={2404.03526},
      archivePrefix={arXiv},
      primaryClass={cs.CR},
      url={https://arxiv.org/abs/2404.03526}, 
}

@misc{wilke2023sevstep,
      title={SEV-Step: A Single-Stepping Framework for AMD-SEV}, 
      author={Luca Wilke and Jan Wichelmann and Anja Rabich and Thomas Eisenbarth},
      year={2023},
      eprint={2307.14757},
      archivePrefix={arXiv},
      primaryClass={cs.CR}
}

@inproceedings{TDXRay,
  title     = {{TDXRay}: Microarchitectural Side-Channel Analysis of
               Intel {TDX} for Real-World Workloads},
  author    = {Hornetz, Tristan and Yavarzadeh, Hosein and Cheu, Albert
               and Gascon, Adria and Gerlach, Lukas and Moghimi, Daniel
               and Schoppmann, Phillipp and Schwarz, Michael
               and Zhang, Ruiyi},
  booktitle = {IEEE Symposium on Security and Privacy (S\&P)},
  year      = {2026},
}

@inproceedings{SNPeek,
  title	= { SNPeek: Side-Channel Analysis for Privacy Applications on Confidential VMs},
  author	= {Ruiyi Zhang and Albert Cheu and Adria Gascon and Daniel Moghimi and Phillipp Schoppmann and Michael Schwarz and Octavian Suciu},
  year	= {2026},
  booktitle	= {Network and Distributed System Security (NDSS)}
}

@inproceedings{tdxploit,
  author       = {Fabian Rauscher and Luca Wilke and Hannes Weissteiner and Thomas Eisenbarth and Daniel Gruss},
  title        = {{TDXploit: Novel Techniques for Single-Stepping and Cache Attacks on Intel TDX}},
  booktitle    = {Proceedings of the 34th USENIX Security Symposium},
  series       = {USENIX Security '25},
  year         = {2025},
  month        = aug,
  address      = {Seattle, WA, USA},
  publisher    = {USENIX Association}
}

@inproceedings{sailor,
  author    = {Neelu S. Kalani and Thomas Bourgeat and Guerney D. H. Hunt and Wojciech Ozga},
  title     = {Save what must be saved: Secure context switching with {Sailor}},
  booktitle = {Proceedings of the 34th USENIX Security Symposium (USENIX Security)},
  year      = {2025},
  publisher = {USENIX Association},
}

@inproceedings{tdxdown,
author = {Wilke, Luca and Sieck, Florian and Eisenbarth, Thomas},
title = {TDXdown: Single-Stepping and Instruction Counting Attacks against Intel TDX},
year = {2024},
isbn = {9798400706363},
publisher = {Association for Computing Machinery},
address = {New York, NY, USA},
url = {https://doi.org/10.1145/3658644.3690230},
doi = {10.1145/3658644.3690230},
booktitle = {Proceedings of the 2024 on ACM SIGSAC Conference on Computer and Communications Security},
pages = {79–93},
numpages = {15},
location = {Salt Lake City, UT, USA},
series = {CCS '24}
}

@misc{schlüter2024heckler,
      title={Heckler: Breaking Confidential VMs with Malicious Interrupts}, 
      author={Benedict Schlüter and Supraja Sridhara and Mark Kuhne and Andrin Bertschi and Shweta Shinde},
      year={2024},
      eprint={2404.03387},
      archivePrefix={arXiv},
      primaryClass={cs.CR}
}

@inproceedings {sev_io_cve,
  author = {Mengyuan Li and Yinqian Zhang and Zhiqiang Lin and Yan Solihin},
  title = {Exploiting Unprotected {I/O} Operations in {AMD{\textquoteright}s} Secure Encrypted Virtualization},
  booktitle = {28th USENIX Security Symposium (USENIX Security 19)},
  year = {2019},
  isbn = {978-1-939133-06-9},
  address = {Santa Clara, CA},
  pages = {1257--1272},
  url = {https://www.usenix.org/conference/usenixsecurity19/presentation/li-mengyuan},
  publisher = {USENIX Association},
  month = aug
}

@inproceedings{buhren2021one,
  title={One glitch to rule them all: Fault injection attacks against amd's secure encrypted virtualization},
  author={Buhren, Robert and Jacob, Hans-Niklas and Krachenfels, Thilo and Seifert, Jean-Pierre},
  booktitle={Proceedings of the 2021 ACM SIGSAC Conference on Computer and Communications Security},
  pages={2875--2889},
  year={2021}
}

@INPROCEEDINGS{coldboot,
  author={Yitbarek, Salessawi Ferede and Aga, Misiker Tadesse and Das, Reetuparna and Austin, Todd},
  booktitle={2017 IEEE International Symposium on High Performance Computer Architecture (HPCA)}, 
  title={Cold Boot Attacks are Still Hot: Security Analysis of Memory Scramblers in Modern Processors}, 
  year={2017},
  volume={},
  number={},
  pages={313-324},
  doi={10.1109/HPCA.2017.10}}

@ARTICLE{bussnoop,
  author={Moon, Hyungon and Lee, Hojoon and Heo, Ingoo and Kim, Kihwan and Paek, Yunheung and Kang, Brent Byunghoon},
  journal={IEEE Transactions on Dependable and Secure Computing}, 
  title={Detecting and Preventing Kernel Rootkit Attacks with Bus Snooping}, 
  year={2017},
  volume={14},
  number={2},
  pages={145-157},
  doi={10.1109/TDSC.2015.2443803}}

@inproceedings{busleak,
  author = {Zhuang, Xiaotong and Zhang, Tao and Pande, Santosh},
  title = {HIDE: an infrastructure for efficiently protecting information leakage on the address bus},
  year = {2004},
  isbn = {1581138040},
  publisher = {Association for Computing Machinery},
  address = {New York, NY, USA},
  url = {https://doi.org/10.1145/1024393.1024403},
  doi = {10.1145/1024393.1024403},
  booktitle = {Proceedings of the 11th International Conference on Architectural Support for Programming Languages and Operating Systems},
  pages = {72–84},
  numpages = {13},
  location = {Boston, MA, USA},
  series = {ASPLOS XI}
}

@inproceedings{li2022systematic,
  title={A systematic look at ciphertext side channels on AMD SEV-SNP},
  author={Li, Mengyuan and Wilke, Luca and Wichelmann, Jan and Eisenbarth, Thomas and Teodorescu, Radu and Zhang, Yinqian},
  booktitle={2022 IEEE Symposium on Security and Privacy (SP)},
  pages={337--351},
  year={2022},
  organization={IEEE}
}

@inproceedings{wang2023pwrleak,
  title={PwrLeak: Exploiting Power Reporting Interface for Side-Channel Attacks on AMD SEV},
  author={Wang, Wubing and Li, Mengyuan and Zhang, Yinqian and Lin, Zhiqiang},
  booktitle={International Conference on Detection of Intrusions and Malware, and Vulnerability Assessment},
  pages={46--66},
  year={2023},
  organization={Springer}
}

@article{hetzelt2017security,
  title={Security analysis of encrypted virtual machines},
  author={Hetzelt, Felicitas and Buhren, Robert},
  journal={ACM SIGPLAN Notices},
  volume={52},
  number={7},
  pages={129--142},
  year={2017},
  publisher={ACM New York, NY, USA}
}

@misc{sev_trusted_io,
  title={AMD SEV-TIO: Trusted I/O for Secure Encrypted Virtualization},
  year={2024},
  note={\url{https://www.amd.com/system/files/documents/sev-tio-whitepaper.pdf}}
}

@misc{tdx_trusted_io,
  title={Software Enabling for Intel® TDX in Support of TEE-I/O},
  year={2024},
  note={\url{https://cdrdv2-public.intel.com/742542/software-enabling-for-tdx-tee-io-fixed.pdf}}
}

@inproceedings{core_gapped_cvm,
  title	= {Sharing is leaking: blocking transient-execution attacks with core-gapped confidential VMs},
  author	= {Charly Castes and Andrew Baumann},year	= {2024},
  URL	= {https://doi.org/10.1145/3622781.3674190},
  booktitle	= {29th ACM International Conference on Architectural Support for Programming Languages and Operating Systems, Volume 4 (ASPLOS '24)}
}

@INPROCEEDINGS{cubevisor,
  author={Chen, Jiayun and Zhou, Qihang and Yan, Xiaolong and Jiang, Nan and Jia, Xiaoqi and Zhang, Weijuan},
  booktitle={2024 Annual Computer Security Applications Conference (ACSAC)}, 
  title={CubeVisor: A Multi-realm Architecture Design for Running VM with ARM CCA}, 
  year={2024},
  volume={},
  number={},
  pages={1-13},
  doi={10.1109/ACSAC63791.2024.00023}
}

@inproceedings{li2021twinvisor,
  title={Twinvisor: Hardware-isolated confidential virtual machines for arm},
  author={Li, Dingji and Mi, Zeyu and Xia, Yubin and Zang, Binyu and Chen, Haibo and Guan, Haibing},
  booktitle={Proceedings of the ACM SIGOPS 28th Symposium on Operating Systems Principles},
  pages={638--654},
  year={2021}
}

@INPROCEEDINGS{hypertee,
  author={Bai, Yunkai and Li, Peinan and Huang, Yubiao and Huang, Michael C. and Zhao, Shijun and Zhao, Lutan and Zhang, Fengwei and Meng, Dan and Hou, Rui},
  booktitle={2024 57th IEEE/ACM International Symposium on Microarchitecture (MICRO)}, 
  title={HyperTEE: A Decoupled TEE Architecture with Secure Enclave Management}, 
  year={2024},
  volume={},
  number={},
  pages={105-120},
  doi={10.1109/MICRO61859.2024.00018}
}

@inproceedings{cove,
author = {Sahita, Ravi and Shanbhogue, Vedvyas and Bresticker, Andrew and Khare, Atul and Patra, Atish and Ortiz, Samuel and Reid, Dylan and Kanwal, Rajnesh},
title = {CoVE: Towards Confidential Computing on RISC-V Platforms},
year = {2023},
isbn = {9798400701405},
publisher = {Association for Computing Machinery},
address = {New York, NY, USA},
url = {https://doi.org/10.1145/3587135.3592168},
doi = {10.1145/3587135.3592168},
booktitle = {Proceedings of the 20th ACM International Conference on Computing Frontiers},
pages = {315–321},
numpages = {7},
location = {Bologna, Italy},
series = {CF '23}
}

@misc{riscv_unprivileged_spec,
  title={The RISC-V Instruction Set Manual Volume I: Unprivileged ISA},
  year={2024},
  note={\url{https://github.com/riscv/riscv-isa-manual/releases/download/Ratified-IMAFDQC/riscv-spec-20191213.pdf}},
}

@misc{riscv_privileged_spec,
  title={The RISC-V Instruction Set Manual Volume II: Privileged Architecture},
  year={2024},
  note={\url{https://github.com/riscv/riscv-isa-manual/releases/download/Priv-v1.12/riscv-privileged-20211203.pdf}},
}

@misc{plic,
  title={riscv-plic-spec},
  note={\url{https://github.com/riscv/riscv-plic-spec}}
}

@misc{clint,
  title={SiFive Interrupt Cookbook},
  note={\url{https://starfivetech.com/uploads/sifive-interrupt-cookbook-v1p2.pdf}}
}

@article{chen2007daonity,
  title={Daonity--grid security from two levels of virtualization},
  author={Chen, Haibo and Chen, Jieyun and Mao, Wenbo and Yan, Fei},
  journal={information security technical report},
  volume={12},
  number={3},
  pages={123--138},
  year={2007},
  publisher={Elsevier}
}

@inproceedings {ExitlessVM,
  author = {Zeyu Mi and Dingji Li and Haibo Chen and Binyu Zang and Haibing Guan},
  title = {(Mostly) Exitless {VM} Protection from Untrusted Hypervisor through Disaggregated Nested Virtualization},
  booktitle = {29th USENIX Security Symposium (USENIX Security 20)},
  year = {2020},
  isbn = {978-1-939133-17-5},
  pages = {1695--1712},
  url = {https://www.usenix.org/conference/usenixsecurity20/presentation/mi},
  publisher = {USENIX Association},
  month = aug
}

@inproceedings{Zhang2023Cachewarp,
  title = {{CacheWarp}: Software-based Fault Injection using Selective State Reset},
  author = {Zhang, Ruiyi and Gerlach, Lukas and Weber, Daniel and Hetterich, Lorenz and L{\"u}, Youheng and Kogler, Andreas and Schwarz, Michael},
  booktitle = {33rd USENIX Security Symposium (USENIX Security 24)},
  year = {2024},
}

@inproceedings {core-slicing,
  author = {Ziqiao Zhou and Yizhou Shan and Weidong Cui and Xinyang Ge and Marcus Peinado and Andrew Baumann},
  title = {Core slicing: closing the gap between leaky confidential {VMs} and bare-metal cloud},
  booktitle = {17th USENIX Symposium on Operating Systems Design and Implementation (OSDI 23)},
  year = {2023},
  isbn = {978-1-939133-34-2},
  address = {Boston, MA},
  pages = {247--267},
  url = {https://www.usenix.org/conference/osdi23/presentation/zhou-ziqiao},
  publisher = {USENIX Association},
  month = jul
}

@techreport{rocketchip,
  title={The Rocket Chip Generator},
  author={Krste Asanovi{\'c} and Rimas Avizienis and Jonathan Bachrach and Scott Beamer and David Biancolin and Christopher Celio and Henry Cook and Palmer Dabbelt and John R. Hauser and Adam M. Izraelevitz and Sagar Karandikar and Benjamin Keller and Donggyu Kim and Jack Koenig and Yunsup Lee and Eric Love and Martin Maas and Albert Magyar and Howard Mao and Miquel Moret{\'o} and Albert J. Ou and David A. Patterson and Brian C. Richards and Colin Schmidt and Stephen Twigg and Huy D. Vo and Andrew Waterman},
  number={UCB/EECS-2016-17},
  institution={EECS Department, University of California, Berkeley},
  year={2016},
  url={http://www2.eecs.berkeley.edu/Pubs/TechRpts/2016/EECS-2016-17.html}
}

@article{chipyard,
  author={Amid, Alon and Biancolin, David and Gonzalez, Abraham and Grubb, Daniel and Karandikar, Sagar and Liew, Harrison and Magyar,   Albert and Mao, Howard and Ou, Albert and Pemberton, Nathan and Rigge, Paul and Schmidt, Colin and Wright, John and Zhao, Jerry and Shao, Yakun Sophia and Asanovi\'{c}, Krste and Nikoli\'{c}, Borivoje},
  journal={IEEE Micro},
  title={Chipyard: Integrated Design, Simulation, and Implementation Framework for Custom SoCs},
  year={2020},
  volume={40},
  number={4},
  pages={10-21},
  doi={10.1109/MM.2020.2996616},
  ISSN={1937-4143},
}

@misc{tilelink,
  title={SiFive TileLink Specification},
  note={\url{https://starfivetech.com/uploads/tilelink_spec_1.8.1.pdf}}
}

@misc{verilator,
  title={Verilator},
  year={2024},
  note={\url{https://github.com/verilator/verilator}}
}

@misc{kvmtool,
  title={kvmtool},
  year={2024},
  note={\url{https://git.kernel.org/pub/scm/linux/kernel/git/will/kvmtool.git}}
}

@misc{vivado,
  title = {Vivado Design Suite},
  year={2025},
  note = {\url{https://www.amd.com/en/products/software/adaptive-socs-and-fpgas/vivado.html}}
}

@misc{opensbi,
  title={opensbi},
  year={2024},
  note={\url{https://github.com/riscv-software-src/opensbi}}
}

@misc{virtio,
  title={Virtual {I/O} Device ({VIRTIO}) Version 1.2},
  author={Tsirkin, Michael S. and Huck, Cornelia},
  howpublished={OASIS Committee Specification 01},
  year={2022},
  note={\url{https://docs.oasis-open.org/virtio/virtio/v1.2/virtio-v1.2.html}}
}

@misc{riscv-sbi,
  title={RISC-V Supervisor Binary Interface Specification},
  author={{RISC-V International}},
  year={2024},
  note={\url{https://github.com/riscv-non-isa/riscv-sbi-doc}}
}

@misc{rv8Bench,
  title={RV8 Benchmark Suite},
  year={2024},
  note={\url{https://github.com/michaeljclark/rv8-bench}},
}

@misc{coremark,
  title={coremark-pro},
  note={\url{https://github.com/eembc/coremark-pro}}
}

@misc{redisbench,
  title={redis benchmark},
  year={2024},
  note={\url{https://github.com/redis/redis}}
}

@misc{memcachedbench,
  title={memcached benchmark},
  year={2024},
  note={\url{http://memcached.org/latest}},
}

@misc{iozonebench,
  title={IOZONE Benchmark},
  year={2024},
  note={\url{https://github.com/pantheon-systems/iozone.git}}
}

@misc{vcu118,
  title = {AMD Virtex™ UltraScale+™ FPGA VCU118 Evaluation Kit}, 
  note = {\url{https://www.amd.com/en/products/adaptive-socs-and-fpgas/evaluation-boards/vcu118.html}}
}

@misc{asid-cve,
  title = {Insufficient Granularity of Access Control in {SEV} Firmware},
  note = {\url{https://www.amd.com/en/resources/product-security/bulletin/amd-sb-3023.html}}
}

@misc{salus,
  author = {{Rivos Inc.}},
  title = {{Salus}: A {RISC-V} Hypervisor for {TEE} Development},
  note = {\url{https://github.com/rivosinc/salus}}
}

@misc{cve-2024-25742,
  title = {{CVE-2024-25742}},
  note = {\url{https://www.cve.org/CVERecord?id=CVE-2024-25742}}
}

@misc{cve-2024-25743,
  title = {{CVE-2024-25743}},
  note = {\url{https://www.cve.org/CVERecord?id=CVE-2024-25743}}
}

@misc{cve-2024-25744,
  title = {{CVE-2024-25744}},
  note = {\url{https://www.cve.org/CVERecord?id=CVE-2024-25744}}
}

@misc{cve-2021-26340,
  title = {{CVE-2021-26340}},
  note = {\url{https://www.cve.org/CVERecord?id=CVE-2021-26340}}
}

@misc{cve-2023-20592,
  title = {{CVE-2023-20592}},
  note = {\url{https://www.cve.org/CVERecord?id=CVE-2023-20592}}
}

@misc{cve-2020-12967,
  title = {{CVE-2020-12967}},
  note = {\url{https://www.cve.org/CVERecord?id=CVE-2020-12967}}
}

@misc{cve-2025-54509,
  title = {{CVE-2025-54509}},
  note = {\url{https://www.cve.org/CVERecord?id=CVE-2025-54509}}
}

@misc{cve-2025-0033,
  title = {{CVE-2025-0033}},
  note = {\url{https://www.cve.org/CVERecord?id=CVE-2025-0033}}
}

@misc{cve-2026-40671,
  title = {{CVE-2026-40671}},
  note = {\url{https://www.cve.org/CVERecord?id=CVE-2026-40671}}
}

@misc{amdsb3013,
  author = {{AMD}},
  title = {Performance Counter Side Channel},
  note = {Security Bulletin {AMD-SB-3013}}
}

@INPROCEEDINGS {INCOGNITOS,
author = { Duy, Kha Dinh and Kim, Jaeyoon and Lim, Hajeong and Lee, Hojoon },
booktitle = { 2025 IEEE Symposium on Security and Privacy (SP) },
title = {{ INCOGNITOS: A Practical Unikernel Design for Full-System Obfuscation in Confidential Virtual Machines }},
year = {2025},
volume = {},
ISSN = {},
pages = {4192-4209},
doi = {10.1109/SP61157.2025.00222},
url = {https://doi.ieeecomputersociety.org/10.1109/SP61157.2025.00222},
publisher = {IEEE Computer Society},
address = {Los Alamitos, CA, USA},
month =May}

@inproceedings{tetd,
  title={{TETD}: Trusted Execution in Trust Domains},
  author={Wang, Zhanbo and Zhan, Jiaxin and Ding, Xuhua and Zhang, Fengwei and Hu, Ning},
  booktitle={34th USENIX Security Symposium (USENIX Security 25)},
  pages={1187--1206},
  year={2025}
}

@misc{cyclictest,
  title={cyclictest: Cyclic Test for RT-Preempt Latency},
  author={Thomas Gleixner and Clark Williams},
  note={\url{https://git.kernel.org/pub/scm/utils/rt-tests/rt-tests.git}},
}

@inproceedings{serval,
  author    = {Luke Nelson and James Bornholt and Ronghui Gu and Andrew Baumann and Emina Torlak and Xi Wang},
  title     = {Serval: Scaling Symbolic Evaluation for Automated Verification of Systems Code},
  booktitle = {Proceedings of the 27th ACM Symposium on Operating Systems Principles (SOSP)},
  pages     = {225--242},
  year      = {2019},
  publisher = {ACM},
}

@misc{iopmp,
  year  = 2024,
  title = {RISC-V IOPMP Architecture Specification},
  author = {{RISC-V IOPMP Task Group}},
  note  = {\url{https://github.com/riscv-non-isa/iopmp-spec}},
  lastaccessed = "October 28, 2024",
}

@inproceedings{zion,
  author    = {Jie Wang and Juan Wang and Yinqian Zhang},
  title     = {Zion: A Practical Confidential Virtual Machine Architecture on Commodity RISC-V Processors},
  booktitle = {Proceedings of the 62nd ACM/IEEE Design Automation Conference (DAC)},
  year      = {2025},
  publisher = {IEEE},
}

@inproceedings{cerberus,
  author    = {Dayeol Lee and Kevin Cheang and Alexander Thomas and Catherine Lu and Pranav Gaddamadugu and Anjo Vahldiek-Oberwagner and Mona Vij and Dawn Song and Sanjit A. Seshia and Krste Asanovi\'{c}},
  title     = {Cerberus: A Formal Approach to Secure and Efficient Enclave Memory Sharing},
  booktitle = {Proceedings of the 2022 ACM SIGSAC Conference on Computer and Communications Security (CCS)},
  year      = {2022},
  publisher = {ACM},
}

@inproceedings{dorami,
  author    = {Mark Kuhne and Stavros Volos and Shweta Shinde},
  title     = {Dorami: Privilege Separating Security Monitor on RISC-V TEEs},
  booktitle = {Proceedings of the 34th USENIX Security Symposium (USENIX Security)},
  year      = {2025},
  publisher = {USENIX Association},
}

@inproceedings{cokemon,
  author    = {Cl\'{e}ment Thorens and Shweta Shinde},
  title     = {CoKeMon: Configurable Kernel Monitoring by Decoupling Isolation},
  booktitle = {Proceedings of the 35th USENIX Security Symposium (USENIX Security)},
  year      = {2026},
  publisher = {USENIX Association},
}

@inproceedings{yan2025relocatevote,
author = {Yuqin Yan and Wei Huang and Ilya Grishchenko and Gururaj Saileshwar and Aastha Mehta and David Lie},
title = {{Relocate-Vote}: Using Sparsity Information to Exploit Ciphertext Side-Channels},
booktitle = {34th USENIX Security Symposium (USENIX Security 25)},
year = {2025},
publisher = {USENIX Association},
}

@misc{amd_psirt,
  title        = {{AMD} Product Security},
  author       = {{Advanced Micro Devices}},
  howpublished = {\url{https://www.amd.com/en/resources/product-security.html}},
  note         = {Security bulletins 2021--2026, accessed November 2026}
}

@misc{intel_psirt,
  title        = {{Intel} Security Center: Security Advisories},
  author       = {{Intel Corporation}},
  howpublished = {\url{https://www.intel.com/content/www/us/en/security-center/default.html}},
  note         = {Advisories 2023--2026, accessed November 2026}
}

@inproceedings{kani-ase-2026,
  author    = {Delmas, R{\'e}mi and Hassan, Zyad and Hu, Qinheping and Kumar, Rahul and
               Monteiro, Felipe R. and Nguyen, Thanh and Palacios, Adri{\'a}n and
               Val, Celina and Tautschnig, Michael and Adam, Justus and
               Schwartz-Narbonne, Daniel and Zech, Carolyn},
  title     = {{Kani}: A Model Checker for {Rust}},
  year      = {2026},
  publisher = {Association for Computing Machinery},
  address   = {New York, NY, USA},
  url       = {https://doi.org/10.1145/3832783.3834499},
  doi       = {10.1145/3832783.3834499},
  booktitle = {Proceedings of the 41st IEEE/ACM International Conference on Automated Software Engineering},
  numpages  = {13},
  location  = {Munich, Germany},
  series    = {ASE '26}
}

\appendices
\section{Attack Reproduction}
\label{sec:repro}

\begin{table}[t]
\centering
\caption{Attack outcomes on CoVE and \papertitle{}.}
\label{tab:repro}
\footnotesize
\setlength{\tabcolsep}{2pt}
\begin{tabular}{llcc}
\toprule
\textbf{Attack} & \textbf{Attack description} & \textbf{CoVE} & \textbf{\papertitle{}} \\
\midrule
WeSee, Heckler     & Flip a check by injection   & \Checkmark  & \XSolidBrush \\
TLB~Poisoning      & Force a fault per access    & \Checkmark  & \XSolidBrush \\
CacheWarp          & Discard a dirty line        & \Checkmark  & \XSolidBrush \\
SEVerity           & Read and rewrite I/O buffer & \Checkmark  & \XSolidBrush \\
STALEUS            & Set the MMIO load value     & \Checkmark  & \XSolidBrush \\
Skyfall            & Read the exported context   & \Checkmark  & \XSolidBrush \\
CounterSEVeillance & Time each resume            & \Checkmark  & \XSolidBrush \\
CrossLine          & Reuse the victim's VMID     & \XSolidBrush & \XSolidBrush \\
RMPocalypse        & Reclaim a confidential page & \XSolidBrush & \XSolidBrush \\
\bottomrule
\end{tabular}
\end{table}

\begin{figure*}[t]
\centering
\includegraphics[width=0.84\textwidth]{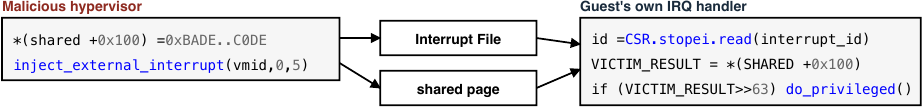}
\caption{The \textbf{Heckler \& WeSee} example.}
\label{fig:atk}
\end{figure*}

Salus~\cite{salus} is the reference security manager of CoVE~\cite{cove}, the
RISC-V confidential VM extension, and its maintainers run it on QEMU. We take
that stack, \texttt{qemu-system-riscv64}, as the undefended baseline,
and \papertitle{} as the defended one. Cache state reset needs an instruction
QEMU does not model, so it runs on a rocket-chip with
\texttt{CDISCARD\_D\_L1} enabled under Verilator.

\noindent\textbf{Attack setup.}
We select the published attacks shown in Table~\ref{tab:repro} and port them
to RISC-V: WeSee (CVE-2024-25742~\cite{cve-2024-25742}), Heckler
(CVE-2024-25743~\cite{cve-2024-25743}, CVE-2024-25744~\cite{cve-2024-25744}),
TLB~Poisoning (CVE-2021-26340~\cite{cve-2021-26340}), CacheWarp
(CVE-2023-20592~\cite{cve-2023-20592}), SEVerity
(CVE-2020-12967~\cite{cve-2020-12967}), STALEUS
(CVE-2025-54509~\cite{cve-2025-54509}), RMPocalypse
(CVE-2025-0033~\cite{cve-2025-0033}), Skyfall
(CVE-2026-40671~\cite{cve-2026-40671}), CounterSEVeillance
(AMD-SB-3013~\cite{amdsb3013}) and CrossLine
(AMD-SB-3023~\cite{asid-cve}). The malicious hypervisor
schedules the victim, donates its memory and serves its device requests, and
otherwise reaches it only through the manager's ABI. We run each attack against
a victim CVM and record whether CoVE permits it.

\noindent\textbf{Heckler \& WeSee example.}
The hypervisor injects an external interrupt into the idle victim's interrupt
file and writes the completion a device would report into the page they share,
as shown in Figure~\ref{fig:atk}. The victim's handler runs the path any driver
runs: it
saves its context, claims the interrupt with \texttt{stopei}, and reads that
completion from the shared page, as a \texttt{\#VC} handler reads the GHCB on
SEV-SNP. The handler trusts the word, so the forged \texttt{0xbade..c0de}
decides the branch the victim takes next: its top bit stands for the device's
authorization, and the victim performs a privileged action it never requested.
Under \papertitle{} each \UMM{} owns its per-domain interrupt context in the
CVM-aware interrupt controller, so the hypervisor has no path to inject and the
interrupt never reaches the victim.

\end{document}